\pdfoutput=1
\documentclass[
superscriptaddress,
nofootinbib,longbibliography,
onecolumn,
notitlepage,
aps]
{revtex4-2}
\usepackage{amsmath,amsfonts,amssymb,amsthm,amsbsy,mathtools}
\usepackage{graphicx}
\usepackage{dcolumn}
\usepackage{bm}
\usepackage{bbold}
\usepackage{mathtools}
\usepackage{xcolor}
\usepackage{tikz}
\usepackage{tikz-cd}
\usepackage{comment}
\usepackage{subfigure}
\usepackage{comment}
\usepackage{soul}
\usepackage{framed}
\usepackage{mdframed}
\usepackage{csquotes}
\usepackage{appendix}
\usepackage{braket}

\usetikzlibrary{arrows.meta}
\tikzset{>={Latex[length=6pt,width=5pt]}}

\newtheorem{proposition}{Proposition}
\newtheorem{theorem}{Theorem}

\newtheorem{lemma}{Lemma}

\usepackage{natbib}
\usepackage[normalem]{ulem}
\usepackage{xcolor}
\usepackage{xspace}
\usepackage{ifthen}
\usepackage{svg}

\usepackage{hyperref}
\begin{document}

\author{Apostolos Giovanakis}
\affiliation{Institute for Theoretical Physics, ETH Zürich, Wolfgang-Pauli-Strasse 27, 8093 Zurich, Switzerland}
\affiliation{Institute for Quantum Optics and Quantum Information (IQOQI), Austrian Academy of Sciences, Boltzmanngasse 3, 1090 Vienna, Austria}
\affiliation{University of Vienna, Faculty of Physics, Boltzmanngasse 5, A-1090 Vienna, Austria}

\author{Sébastien C.~Garmier}
\affiliation{Institute for Theoretical Physics, ETH Zürich, Wolfgang-Pauli-Strasse 27, 8093 Zurich, Switzerland}

\author{Anne-Catherine de la Hamette}
\affiliation{Institute for Theoretical Studies, ETH Zürich, Scheuchzerstrasse 70, 8006 Zürich, Switzerland}
\affiliation{Institute for Theoretical Physics, ETH Zürich, Wolfgang-Pauli-Strasse 27, 8093 Zurich, Switzerland}

\date{\today}

\title{Non-ideal quantum reference frames can provide more information than ideal ones}

\begin{abstract}
A physical reference system described by quantum theory is a quantum reference frame (QRF). Realistic QRFs, such as quantum clocks with bounded energy, have finite resources and are therefore non-ideal, which is generally expected to yield only a limited view of the system they describe. Contrary to this intuition, we show that, in the extra-particle approach, an observer with a non-ideal QRF can access information unavailable relative to an ideal QRF, such as the total charge. For Abelian symmetry groups, we classify the perspectives of QRFs by the resources of both the frame and the system of interest, so that non-ideality becomes a property of the pair rather than of the frame alone. We prove that relational operators generate all symmetry-invariant operators if and only if the total charge is determined by the charge spectrum from the perspective of the QRF, which, for convex spectra, means the frame has no more resources than the system. In this convex setting, two competing effects emerge: a loss of coherence between the system's charge sectors and a gain of invariant information, with an optimal balance when both systems have equal resources. We interpret this gain as arising from the back-reaction of the system onto the frame after relational operations and illustrate this with two examples: a relational momentum translation and sequential relational time measurements. Since finite resources are unavoidable in practice -- especially in gravitational settings, where energy cannot be arbitrarily high -- our results show that non-ideal QRFs need not be a drawback and raise the question of which information is accessible relative to frames whose resources are limited.
\end{abstract}

\maketitle

\section{Introduction}\label{sec: Introduction}

Imagine measuring the position of a buoy with a tape measure, once from a pole fixed in the seabed and once from a small boat rocking on a stormy sea. Relative to the fixed pole, the reading is precise and repeatable. Measuring relative to the boat, the reading is blurred because the boat itself moves. Moreover, a light boat may be pulled towards the buoy as soon as one tightens the tape, so the measurement may also disturb the point it is made from. In classical physics, both effects only make things worse: a rigid and precisely positioned reference frame gives more reliable measurements than one that moves and is easily pushed around by the measurement itself.

All physical observations must ultimately be understood relationally,
that is, relative to a physical system serving as a reference frame.
Assuming that quantum theory can describe those systems,
one is led to consider the possibility of \emph{quantum reference frames} (QRFs), i.e.\ quantum systems serving as reference frames (e.g.\ \cite{Aharonov_1967,Aharonov_1984,Rovelli_1991_QRF,Bartlett_2007,Merriam_2006,Angelo_2011,Giacomini_2017_covariance,Vanrietvelde_2018a,Vanrietvelde_2018b,delaHamette_2020,ballesteros_2020,delaHamette_2021_perspectiveneutral,Castro_Ruiz_2021,Krumm_2021,hoehn2021quantum,Carette_2023,Kabel_2024,Fewster_2024,Garmier_2025,Castro-Ruiz_2025,delahamette2025accessibility}). In practice, QRFs have limited resources, such as bounded energy or momentum, and therefore resemble the boat rather than the pole: they cannot perfectly resolve all degrees of freedom of the observed system. Such QRFs are called \emph{non-ideal}\footnote{Sometimes they are also called \emph{imperfect}.} \cite{Bartlett_2007,delaHamette_2020,delaHamette_2021_perspectiveneutral,Castro_Ruiz_2021,Carette_2023}. Here, we show that, for a quantum frame, the classical picture is incomplete. A non-ideal QRF not only blurs the description of the system of interest. The disturbance of the frame can itself carry information. As a result, an observer who uses a non-ideal frame can learn information that an observer with an \emph{ideal} QRF, with unlimited resources, cannot learn relative to their reference system. We introduce a classification of QRF perspectives based on the resources of the involved systems,
and show how the advantage of non-ideal QRFs over ideal ones depends on them.
Non-ideal QRFs with finite resources naturally arise when considering
limited physical quantities such as energy and momentum,
making them particularly interesting, e.g.\ in gravitational contexts, where we cannot assume
arbitrarily high energy-momentum due to its impact on spacetime curvature \cite{Castro_Ruiz_2017,Peres1960,Garay1995}.
Even in non-gravitational settings, finite resources are a natural assumption from an operational standpoint \cite{Bartlett_2007}, since quantum theory (often) describes the properties of systems in relation to the experimental context and real experiments are performed in finite laboratories with finite resources.

We work in an operational setting: a system of interest $S$ is described relative to a quantum system $A$
serving as a QRF, from the perspective of a (possibly fictitious) laboratory, as is common in quantum information theory \cite{Bartlett_2007}. Within this setting, we use the so-called \emph{extra-particle approach} to QRFs \cite{Castro_Ruiz_2021, Garmier_2025},
which is particularly well-suited to our setting, and consider degrees of freedom in $S$ transforming under an Abelian symmetry group $G$.\footnote{
  Other approaches to QRFs include the quantum information approach \cite{Bartlett_2007}, the perspectival approach \cite{Giacomini_2017_covariance,delaHamette_2020}, the perspective-neutral approach \cite{Vanrietvelde_2018a,Hoehn_2019_trinity,delaHamette_2021_perspectiveneutral}, and the operational approach \cite{Loveridge_2017,Carette_2023,Glowacki_2023}.
}
For example, $G = \mathrm U(1)$ may represent periodic time translations,
in which case $A$ serves as a QRF for time \cite{Salecker1958,Peres1980},
and if $A$ has a bounded energy spectrum, it is non-ideal.
Specifically, we will investigate an effect termed \emph{back-reaction} of $S$ onto $A$,
which was introduced and qualitatively described in \cite{Garmier_2025}:
so-called \emph{relational operations} between $S$ and $A$ influence the QRF when it is non-ideal, allowing relational operations
and \emph{relational measurements} to access more general information
than in the absence of this influence.
We construct explicit examples of this effect, showing that for certain tasks, an observer with a non-ideal QRF can gain more information than an observer with an ideal one,
thereby obtaining an operational advantage. Throughout, we take the algebra generated by relational operators as the largest set of operators that are in principle operationally accessible from within the QRF perspective. The explicitly constructed examples then demonstrate in two situations how such non-relational operators can be realized through relational operations.

The paper is organized as follows:
Section \ref{sec: Perspective of a QRF for Abelian Groups} reviews the extra-particle approach for Abelian symmetry groups.
In Section \ref{sec: Classification of QRF Perspectives} we classify QRF perspectives based on the \emph{resources} of the frame and of the system, leading to notions of \emph{effectively ideal}, \emph{partially ideal},
and \emph{fully non-ideal} QRF perspectives.
Section \ref{sec: What do relational operators generate?} investigates
the mathematical properties of relational operators,
the algebra they generate, and the more general algebra of $G$-invariant operators. The main results of this section are Theorems~\ref{thm 1} and~\ref{thm 2},
which characterize how these spaces of operators are related
for different classes of QRF perspectives. In Section \ref{sec: Accessible Information} we discuss operational consequences of those theorems
and construct examples in which non-ideal QRFs have an operational advantage over ideal QRFs.
Finally, we conclude in Section \ref{sec: Discussion and Outlook}.

\section{Perspectives of QRFs for Abelian Symmetry Groups}\label{sec: Perspective of a QRF for Abelian Groups}

Here we review the extra-particle approach to QRFs \cite{Garmier_2025, Castro_Ruiz_2021}.
Specifically, we consider two quantum systems $A$ and $S$ described from the perspective of a laboratory $L$
with Hilbert space $\mathcal H_{|L} := \mathcal H_A \otimes \mathcal H_S$.
It is assumed that $L$ is equipped with devices such that all possible preparations, transformations, and measurements can be performed in the laboratory to characterize the total system. Our goal is to construct an equivalent description of the system of interest $S$ from the perspective of the quantum system $A$, treating $A$ itself as a QRF.
To this end, beginning in the laboratory perspective,
we will define relational observables between $S$ and $A$ as those which will be represented from the perspective of a QRF, as required by two central principles of the framework \cite{Garmier_2025}. Then, the principles are implemented and the perspective of $A$ is constructed, presenting the explicit form of the isomorphism from the perspective of the laboratory to the perspective of the QRF $A$.
In this work, we restrict to Abelian symmetry groups due to the simplicity of their representation theory.\footnote{
    The framework generalizes to any unimodular Lie group in Ref.~\cite{Garmier_2025}.
}

We call $A$ a QRF for the symmetry group $G$
if $A$ carries a unitary representation $\hat U_A$\footnote{
    All representations of $G$, e.g.~$\hat U_A$, are assumed to be unitary and non-projective.
} of $G$ and possesses a covariant \emph{orientation POVM} $\{ \ket{g}\bra{g}_{A} \;|\; g\in G\}$ (see e.g.\ \cite{Bartlett_2007,Loveridge_2017}).
The orientation POVM indicates the $G$-valued orientation of $A$ relative to $L$ \cite{Bartlett_2007,Castro_Ruiz_2021,Garmier_2025}.
Covariance means that $\hat U_A(g') \ket{g}_A = \ket{g'+g}_A$ for all
$g,g' \in G$, i.e.\ the orientation of $A$ transforms consistently under the global action of the group.
For example, $G = \mathrm U(1)$ could describe the orientation of a reference frame for rotations around a fixed axis, analogous to how the elements of the translation group $G=\mathbb R$ describe possible positions along a line.
If the orientations of the QRF are perfectly distinguishable, the QRF is called \emph{ideal} \cite{Bartlett_2007,delaHamette_2020,delaHamette_2021_perspectiveneutral,Castro_Ruiz_2021,Carette_2023}. Then, $\mathcal H_A = L^2(G)$ and $\hat U_A$ is the left-regular representation of $G$, making the orientation POVM elements mutually orthogonal. Otherwise, the QRF is said to be \emph{non-ideal}. The simplest non-ideal QRF is $\mathcal H_A = \mathbb C$ with a single irreducible representation $\hat U_A$.
This QRF cannot keep track of orientation since $G$ only acts as a phase,
and is accordingly called \emph{trivial}.\footnote{
    In Ref.~\cite{Garmier_2025}, trivial QRFs are defined by the trivial representation, but we will need a slightly more general notion.
}
Essentially, $A$ may be omitted from the overall description if it is trivial, due to $\mathcal H_A\otimes\mathcal H_S\cong\mathcal H_S$.

We assume that $S$ carries a unitary representation $\hat U_S$ of $G$ as well, allowing us to consider orientation-dependent quantities on $S$ relative to the laboratory frame.
From there, we introduce so-called \emph{relational observables}
(e.g\ \cite{Rovelli_1991_QRF,Rovelli_1991_observable,Bartlett_2007}),
representing $G$-dependent degrees of freedom on $S$ relative to the QRF $A$.
Concretely, given a POVM $\{\hat{m}_{S|L}(i)\;|\; i\in I\}$ describing a measurement on the system $S$ from $L$'s perspective, the corresponding \emph{relational}  POVM element is defined as
\begin{equation}\label{a relational operator}
    \hat{M}_{AS|L}(i)=\mathsf{R}_A[\hat{m}_{S|L}(i)],
\end{equation}
with measurement outcomes $i\in I$, where
\begin{equation}\label{relationalization map}
    \mathsf{R}_A[\;\cdot\;]:=\int_{G} dg\, \ket{g}\bra{g}_A\otimes \hat{U}_{S}(g) [\;\cdot\;] \hat{U}_{S}(g)^{\dagger}=|G|\,\mathsf{G}_{AS}\left[\ket{e}\bra{e}_A\otimes \;\cdot\;\right]
\end{equation}
is the \emph{relationalization map} \cite{Bartlett_2007,Loveridge_2017,delaHamette_2021_perspectiveneutral,Castro_Ruiz_2021, Carette_2023}, $|G|$ is the measure of $G$, and $\mathsf{G}_{AS}$ is the \emph{incoherent group averaging map} or \emph{$G$-twirl} \cite{Bartlett_2007}, given by
\begin{equation}
    \mathsf{G}_{AS}[ \;\cdot\;]:=\frac{1}{|G|}\int_{G} dg\,\hat{U}_{AS}(g) [\;\cdot\;] \hat{U}_{AS}(g)^{\dagger}.
\end{equation}
More generally, the relationalization map can be applied to arbitrary operators on $\mathcal{H}_S$, resulting in general \emph{relational operators}. The relationalization map, therefore, provides the link between observables defined from the laboratory perspective and those defined relative to the QRF.
Measuring $\{\hat M_{AS|L}(i) | i \in I\}$ can be understood as first measuring the orientation $\{\ket{g}\bra{g}_A | g \in G\}$ of $A$ relative to $L$, followed by an orientation-corrected measurement $\{\hat m_{S|L}(i) | i \in I\}$ of $S|L$ \cite{Garmier_2025}.

The perspective of the QRF $A$ is then defined from two physically motivated postulates: the \emph{perspective} and \emph{invariance principles} \cite{Garmier_2025}.
The perspective principle captures the idea that from the perspective of a QRF,
relational operators are represented as naturally as possible.\footnote{
    Similar ideas are present in many approaches to QRFs,
    e.g.\ \cite{Aharonov_1967,Aharonov_1984,Angelo_2011,Giacomini_2017_covariance,delaHamette_2020,Vanrietvelde_2018a,Carette_2023,delaHamette_2021_perspectiveneutral,Krumm_2021,Kabel_2024,Castro_Ruiz_2021,Castro-Ruiz_2025}.
}
This principle mathematically translates into the existence of an isomorphism $\hat{V}^{\to A}$ called the \emph{QRF jump} such that the transformed relational operators, in the words of Ref.~\cite[p.~4]{Garmier_2025}, \enquote{act non-trivially only on their own minimal subsystem}, denoted by $S{:}A|A$. This system is represented by the smallest subalgebra of operators containing all relational operators:
\begin{equation}
\mathcal A_{S:A|L}:=
\mathcal O\left[\mathsf R_A[\mathcal O_S]\right],
\end{equation}
where $\mathcal{O}_S$ is the algebra of operators on $\mathcal{H}_S$ and $\mathcal{O}[\mathsf{R}_A[\mathcal{O}_S]]$ is the algebra generated by $\mathsf{R}_A[\mathcal{O}_S]$.\footnote{
    More precisely, \enquote{acting non-trivially on its own minimal subsystem}
    means that the transformed algebra $\mathsf V^{\to A}\circ \mathcal{A}_{S:A|L}$ acts semi-simply on the Hilbert space structure of the target space of $\smash{\hat V^{\to A}}$,
    i.e. that it acts block-diagonally with irreducible blocks \cite{Garmier_2025}.
}
Furthermore, the invariance principle guarantees that the construction of QRF perspectives does not privilege any particular QRF. Since relational operators are $G$-invariant by construction, one has $\mathcal A_{S:A|L} \subseteq \mathsf G_{AS}[\mathcal O_{AS}]$, where $\mathsf G_{AS}[\mathcal O_{AS}]$ denotes the algebra of all operators commuting with the global action of the group. The invariance principle then requires that $\mathsf G_{AS}[\mathcal O_{AS}]$ also acts non-trivially on its own minimal subsystem after the QRF jump.

The perspective of a QRF in the extra-particle approach is defined by imposing the invariance and the perspective principles simultaneously and independently.
An explicit construction is tractable for Abelian symmetry groups \cite{Garmier_2025}. To describe the perspective of $A$,
we denote with $\sigma_{AS}$, $\sigma_A$, and $\sigma_S$
the \emph{charge spectra} of $AS$, $A$, and $S$, respectively.
Charges label the irreducible representations carried by a  system,
and because $G$ is Abelian, combining irreducible representations in tensor products corresponds to adding their charges. The set of all possible charges for $G$, denoted by $\Sigma$, forms an Abelian group by Pontryagin duality. For example, if the symmetry group is $\mathbb{R}$ and represents the one-dimensional spatial translations, the sets $\sigma_A, \sigma_S\subseteq\Sigma=\mathbb R$ are momentum spectra. 
The perspective of $A$ is then governed by the \emph{reduction function}
\begin{equation}\label{kappa function}
        \begin{split}
        \kappa&: \sigma_{AS} \to \mathcal{P}(\sigma_S)\\
        \kappa(r)&:=\sigma_S \cap (r-\sigma_A),
        \end{split}
\end{equation}
where $\mathcal{P}$ is the power set, subtraction refers to Minkowski set subtraction,
and $\kappa(r)$ is called the \emph{reduced spectrum} for a given $r$.\footnote{
    For $r=0$, the reduced spectrum $\kappa(0)$ coincides with
    the one in the perspective-neutral approach to QRFs
    \cite{Vanrietvelde_2018a,Hoehn_2019_trinity, hoehn2021quantum, delaHamette_2021_perspectiveneutral}.
}
In words, the reduced spectrum is the set of charges that $S$ may have, given that
the total charge is equal to $r$. Then, $\kappa(r)$ determines the QRF perspective
by telling us that
the subsystem $S{:}A|A$ given $r$ appears (from within the QRF perspective)
as the subspace $\mathcal H_{\kappa(r),S}$ of $S$ with charges contained in $\kappa(r)$:
the Hilbert space from the perspective of $A$ is
\begin{equation}\label{H|A}
        \mathcal{H}_{|A}:=\hat{V}^{\to A}[\mathcal{H}_A\otimes \mathcal{H}_S]=  \bigoplus_{k\in\kappa( \sigma_{AS})} \bigoplus_{r\in \kappa^{-1}(k)} \mathcal{H}_{r,X} \otimes\mathcal{H}_{k,S},
\end{equation}
where $\mathcal H_{r,X}$ is a one-dimensional Hilbert space carrying the irreducible representation of $G$ with charge $r$.%
\footnote{
    All irreducible representations of an Abelian group are one-dimensional \cite{Weil1965}.
    Mathematically, we can view $\mathcal H_{r,X}$ as a subspace of a fictitious,
    ideal QRF $X$, into which $A$ is embedded \cite{Garmier_2025}.
}
The QRF jump is
\begin{equation}\label{QRF jump}
    \hat{V}^{\to A} =  \sum_{r\in \sigma_{AS}} \sum_{p\in \kappa(r)} \ket{r}_{X} \otimes \bra{r-p}_A \otimes \ket{p}\bra{p}_S,
\end{equation}
where $\ket{p}_S$, $\ket{r-p}_A$, and $\ket{r}_X$ denote charge eigenstates, that is, each is an element of an orthonormal basis induced by a unitary representation of $G$, e.g.~the momentum basis for $G=\mathbb R$.\footnote{
    For non-compact groups, e.g.~$G=\mathbb R$, the charge eigenstates are delta-normalized, sums become integrals, and the direct sums in Eqs.~\eqref{H|A}--\eqref{overlineS:A|A} become direct integrals \cite{Neumann1949}. We treat this case formally.
}
Likewise, the algebra generated by relational operators from the perspective of $A$ reads
\begin{equation}\label{S:A|A}
        \mathcal{A}_{S:A|A}:=\mathsf{V}^{\to A}[\mathcal{A}_{S:A|L}] =\bigoplus_{k\in\kappa( \sigma_{AS})} \left( \bigoplus_{r\in \kappa^{-1}(k)} \hat{\mathrm{id}}_{r,X} \right) \otimes \mathcal{O}_{k,S}.
\end{equation}
This implements the perspective principle, with $\mathcal H_{k,S}$ for $k \in \kappa(\sigma_{AS})$
the (generalized \cite{Barnum2004,Rio2015,Chiribella2018}) minimal subsystem where those operators act non-trivially.
To implement the invariance principle, we introduce the commutant
$\mathcal{A}_{\overline{S:A}|L} :=
\{\hat{O}\in \mathsf{G}_{AS}[\mathcal{O}_{AS}]:[\hat{O}, \mathcal{A}_{S:A|L}]=0\}$,
since the algebra $\mathsf G_{AS}[\mathcal O_{AS}]$ of $G$-invariant operators is jointly generated by $\mathcal A_{S:A|L}$ and $\mathcal A_{\overline{S:A}|L}$.\footnote{
    $\mathcal{A}_{\overline{S:A}|L}$
    is often called the \emph{extra particle} in the literature,
    because, in the case of the centrally extended Galilei group,
    it resembles the algebra of a quantum particle \cite{Castro_Ruiz_2021}.
}
The commutant from the perspective of the QRF becomes \cite{Garmier_2025}
\begin{equation}\label{overlineS:A|A}
    \mathcal{A}_{\overline{S:A}|A} := \mathsf{V}^{\to A}[\mathcal{A}_{\overline{S:A}|L}] = \bigoplus_{k\in\kappa( \sigma_{AS})} \left(\bigoplus_{r\in \kappa^{-1}(k)}\mathcal{O}_{r,X}\right)  \otimes \hat{\mathrm{id}}_{k,S},
\end{equation}
thereby fulfilling the invariance principle.

The form of $\mathcal{A}_{S:A|A}$ illustrates that $S{:}A|A$
is a direct sum of sectors isomorphic to \enquote{pieces}
of the system $S|L$, because $\mathcal{H}_{k,S} \subseteq \mathcal{H}_S$.
These subspaces may overlap non-trivially, giving rise to superselection of sectors
defined by the sets $k \in \kappa(\sigma_{AS})$.
In particular, a general operator $\hat{A}_{S:A|A} \in \mathcal{A}_{S:A|A}$ is written as
\begin{equation}\label{arbitrary op in S:A|A}
    \hat{A}_{S:A|A} =\sum_{k\in \kappa(\sigma_{AS})}\sum_{r\in \kappa^{-1}(k)}\mathrm{\hat{id}}_{r,X}\otimes \hat{A}_{k,S}=\sum_{r\in \sigma_{AS}} \mathrm{\hat{id}}_{r,X}\otimes \hat{A}_{\kappa(r),S},
\end{equation}
where $\hat{A}_{\kappa(r),S}\in \mathcal{O}_{\kappa(r),S}$ are \emph{arbitrary} for each $\kappa(r)$.
Note that different charges $r_1\neq r_2$ may result in the same set $\kappa(r_1) = \kappa(r_2)$,
in which case $\smash{\hat A_{\kappa(r_1),S} = \hat A_{\kappa(r_2),S}}$.
In that sense, the operator \enquote{spreads} over multiple total-charge sectors. Conversely, when the reduction function is injective, different total charges result in different reduced spectra,
and the operators $\hat A_{\kappa(r),S}$ are in one-to-one correspondence
with total charge values $r$.

Relational operators may significantly differ from general operators in $S{:}A|A$, since the QRF jump transforms relational operators \eqref{a relational operator} into
\begin{equation}\label{relational operator 1}
    \hat{F}_{S:A|A}:= \mathsf{V}^{\to A}[\hat{F}_{S:A|L}] = \sum_{r\in \sigma_{AS}} \mathrm{\hat{id}}_{r,X}\otimes \hat{\pi}_{\kappa(r),S} \,\hat{f}_S \,\hat{\pi}_{\kappa(r),S}=\sum_{r\in \sigma_{AS}} \mathrm{\hat{id}}_{r,X}\otimes\sum_{p,p'\in \kappa(r)} {f}_{p,p'} \ket{p}\bra{p'}_S,
\end{equation}
where $f_{p,p'}=\bra{p}\hat f_{S} \ket{p'}_S$. Given $p,p'\in \sigma_S$, if
there exist distinct $r_1,r_2 \in \sigma_{AS}$ such that $p,p' \in \kappa(r_1) \cap \kappa(r_2)$,
then $f_{p,p'}$ is supported on multiple total-charge sectors;
this can happen even for $\kappa(r_1) \neq \kappa(r_2)$.
This shows that while general operators of $S{:}A|A$ can be constrained to a single $\kappa$-sector,
relational operators tend to spread over multiple ones. This leads to a discrepancy between relational operators and the algebra they generate:
\begin{equation}\label{discrepancy}
    \mathsf{R}_A[\mathcal{O}_S] \subsetneqq \mathcal{A}_{S:A|L}.
\end{equation}
This possible discrepancy is the main subject of the present paper.

\section{Classification of QRF Perspectives} \label{sec: Classification of QRF Perspectives}

In the extra-particle framework, an ideal QRF $A$ for an Abelian symmetry group carries the regular group representation with $\sigma_A = \Sigma$, with $\Sigma$ the set of all possible charges of $G$. Consequently, the structure of an ideal perspective is determined by a constant reduction function: $\kappa(r)=\sigma_S$ for every $r\in \sigma_{AS}$. By contrast, a non-ideal QRF carries a proper subrepresentation of the regular representation. As this subrepresentation is characterized by an arbitrary set of charges $\sigma_A\subsetneq \Sigma$, the structure of the perspective of a non-ideal QRF varies depending on \emph{both} the QRF and the system of interest. Intuitively, $\sigma_A$ can be interpreted as the \emph{available resources of the reference frame $A$} to potentially resolve the degrees of freedom of $S$. We will also refer to $\sigma_S$ as the \emph{resources of $S$} or the necessary resources, emphasizing its interpretation as the resources required by the QRF for the complete description of $S$. To address the diversity of non-ideal perspectives, we categorize them by the structure of the algebra generated by relational operators.

As argued in Section \ref{sec: Perspective of a QRF for Abelian Groups}, the perspective of a QRF is determined by the reduction function. We can thus classify QRF perspectives based on $\kappa$. In particular, we focus on the set of total charges
\begin{equation}\label{R_I}
    R_{I} := \bigl\{ r \in \sigma_{AS} \;\big|\;  \kappa(r)=\sigma_S \bigr\},
\end{equation}
because the structure of $S{:}A|A$ is identical to that of $S|L$ \emph{for the total charges in $ R_I$}.
Intuitively, this means that the QRF possesses enough resources to 
resolve \emph{all} the degrees of freedom of $S|L$ for $r \in R_I$. If $R_I = \sigma_{AS}$, the perspective of the QRF is called \emph{effectively ideal}, as its reduction function coincides with that of an ideal QRF. In other words, a non-ideal QRF can still resolve the structure of $S|L$ in all total-charge sectors if it is effectively ideal.\footnote{An effectively ideal QRF for $G=
\mathbb{R}$ with an interval $\sigma_A$ is necessarily ideal, as proved in App.~\ref{app: Proof of Classification of QRF Perspectives}.} However, if $ \varnothing \neq R_I \subsetneq \sigma_{AS}$, $A$ resembles an ideal QRF \emph{only for some} total charges, and we call its perspective \emph{partially ideal}.
If $R_I$ contains a single total charge, namely, there exists exactly one sector isomorphic to $S|L$, then the perspective of $A$ is the least partially ideal perspective,
which will later be called \emph{optimal}.
Finally, if $R_I$ is empty,
the perspective of the QRF is called \emph{fully non-ideal}, because each reduced spectrum is a proper subset of $\sigma_S$. As a result, $\mathcal{O}_{k,S}\subsetneq \mathcal{O}_S$ for each $k\in \kappa(\sigma_{AS})$, showing that the structure of $S{:}A|A$ deviates significantly from that of $S|L$.

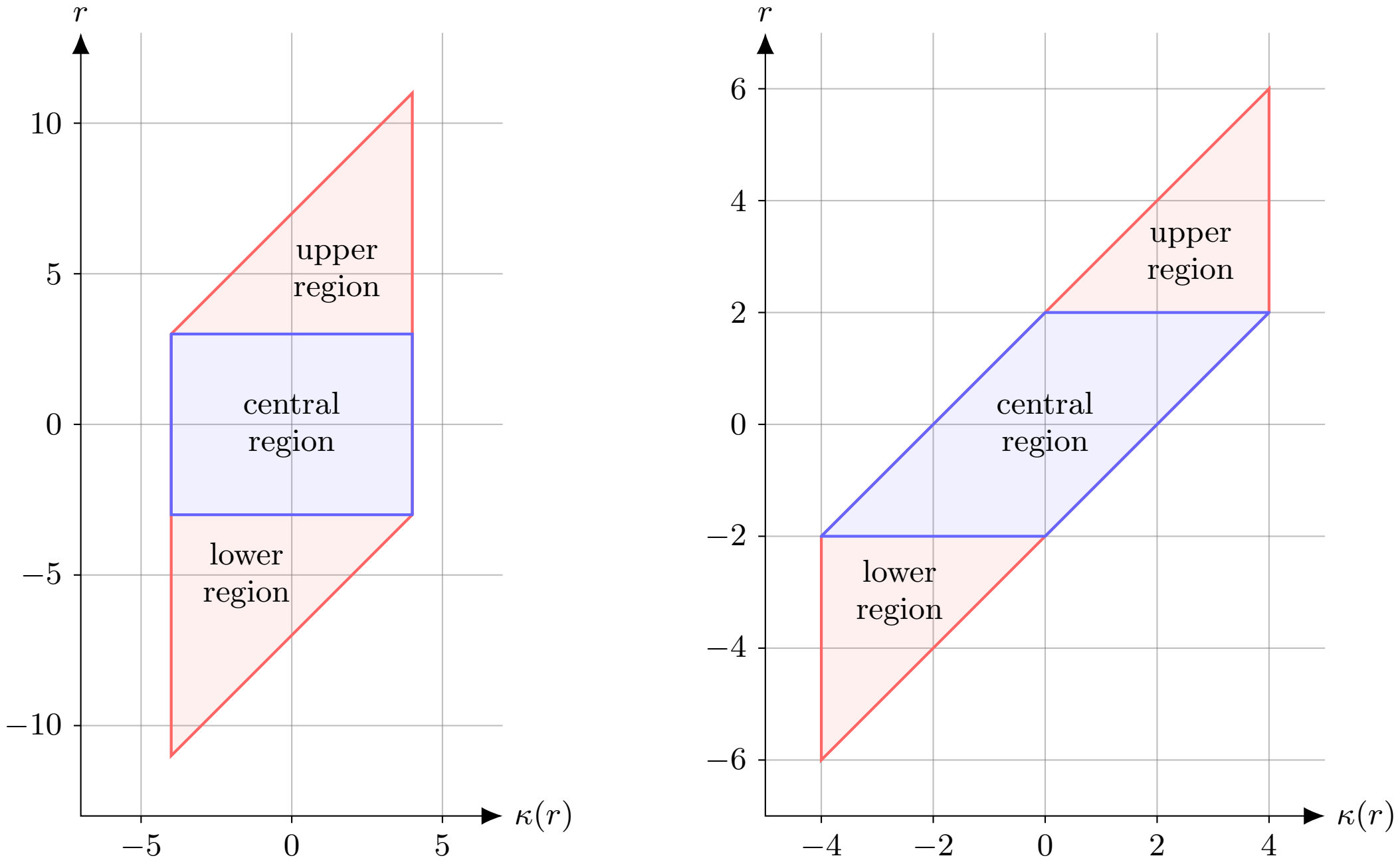
\begin{figure}[!ht]
    \centering
    \begin{tikzpicture}[x=0.3cm,y=0.3cm]
        \begin{scope}
            \foreach \x in {-5,0,5}{
                \draw[gray,opacity=0.5] (\x,-13) -- (\x,13);
            };
            \foreach \y in {-10,-5,...,10}{
                \draw[gray,opacity=0.5] (-7,\y) -- (7,\y);
            };
        
            \draw[<->] (-7,13) node[above] {$r$} -- (-7,-13) -- (7,-13) node[right] {$\kappa(r)$};

            \fill[red!60!white,fill opacity=0.1] (-4,3) -- (4,11) -- (4,3) -- cycle;
            \fill[red!60!white,fill opacity=0.1] (-4,-3) -- (-4,-11) -- (4,-3) -- cycle;
            \draw[thick,red!60!white] (-4,-11) -- (4,-3) -- (4,11) -- (-4,3) -- cycle;

            \begin{scope}
            \clip (0,4) -- (-3,4) -- ++(135:0.4pt) -- ++(-2,-2) -- ++(-45:0.4pt) -- (-5,-4) -- (3,-4) -- ++(-45:0.4pt) -- ++(2,2) -- ++(135:0.4pt) -- (5,4) -- cycle;
            \draw[thick,blue!60!white,fill=blue!60!white,fill opacity=0.1] (-4,-3) rectangle (4,3);
            \end{scope}

            \foreach \x in {-5,0,5}{
                \draw[] (\x,-13) -- ++(0,-2pt) node[below] {$\x$};
            };
            \foreach \y in {-10,-5,...,10}{
                \draw[] (-7,\y) -- ++(-2pt,0) node[left] {$\y$};
            };
            
            \node[align=center] at (0,0) {central\\region};
            \node[align=center] at (1.5,5) {upper\\region};
            \node[align=center] at (-1.5,-5) {lower\\region};
        \end{scope}

        \begin{scope}[shift={(25,0)},x=0.557142857cm,y=0.557142857cm]
            \foreach \x in {-4,-2,...,4}{
                \draw[gray,opacity=0.5] (\x,-7) -- (\x,7);
            };
            \foreach \y in {-6,-4,...,6}{
                \draw[gray,opacity=0.5] (-5,\y) -- (5,\y);
            };
        
            \draw[<->] (-5,7) node[above] {$r$} -- (-5,-7) -- (5,-7) node[right] {$\kappa(r)$};

            \fill[red!60!white,fill opacity=0.1] (0,2) -- (4,6) -- (4,2) -- cycle;
            \fill[red!60!white,fill opacity=0.1] (0,-2) -- (-4,-6) -- (-4,-2) -- cycle;
            \draw[thick,red!60!white] (4,6) -- (4,2) -- (-4,-6) -- (-4,-2) -- cycle;

            \begin{scope}
            \clip (-4,3) -- ++(-0.4pt,0) -- ++(0,-6) -- (4,-3) -- ++(0.4pt,0) -- ++(0,6) -- cycle;
            \draw[thick,blue!60!white,fill=blue!60!white,fill opacity=0.1] (-4,-2) -- (0,-2) -- (4,2) -- (0,2) -- cycle;
            \end{scope}

            \foreach \x in {-4,-2,...,4}{
                \draw[] (\x,-7) -- ++(0,-2pt) node[below] {$\x$};
            };
            \foreach \y in {-6,-4,...,6}{
                \draw[] (-5,\y) -- ++(-2pt,0) node[left] {$\y$};
            };
            
            \node[align=center] at (0,0) {central\\region};
            \node[align=center] at (2.6,3) {upper\\region};
            \node[align=center] at (-2.6,-3) {lower\\region};
        \end{scope}
    \end{tikzpicture}
    
    \caption{The reduced spectrum $\kappa(r)$ as a function of $r$ in two cases; diagrams of this type were introduced in \cite{Garmier_2025}; see Ref.~\cite{Garmier_charge_diagrams} for interactive charge diagrams. We consider $G =(\mathbb{R},+)$ and $\sigma_S= [-4,4]$. \textbf{Left:} A partially ideal perspective, with $\sigma_A = [-7,7]$. The central region (blue shaded) forms a rectangle, and the lower and upper regions (red shaded) form triangles. \textbf{Right}: A fully non-ideal perspective, with $\sigma_A = [-2,2]$. The central region (blue shaded) becomes an oblique parallelogram.}\label{FIG.1}
\end{figure}

The QRF perspectives can also be categorized by a 
single scalar quantity. For instance, if $A$ and $S$ 
carry a unitary representation of $G = \mathbb{R}$ 
with momentum spectra that are intervals, the 
resources of the systems can be quantified by the 
diameter of their momentum spectrum, denoted by 
$d_A$ and $d_S$, respectively. Then, the perspective of $A$ is effectively or partially ideal if and 
only if $d_A \geq d_S$. Hence, the classification of perspectives for $G=
\mathbb R$ is equivalently expressed in terms of 
the difference between the \emph{amount of resources} 
of $A$ and $S$. These perspectives can be visually 
described by the graph of $\kappa$: it is divided 
into a lower triangle, a central parallelogram, which 
is rectangular or oblique, and an upper triangle (see
Fig.~\ref{FIG.1}). In App.~\ref{app: Proof of Classification of QRF Perspectives}, we prove that the classification with respect to $d_A-d_S$ 
generalizes to any QRFs with convex $\sigma_A\subseteq H$, where $H\subseteq \Sigma$ is a subgroup with total order. For example, such QRFs are typical for the group of rotations around a fixed axis $G=\mathrm U(1)$ \cite{Garmier_2025, delaHamette_2021_perspectiveneutral, Hoehn_2019_trinity,hoehn2021quantum, Chataignier_2024}.

In conclusion, the structure of $S{:}A|A$ solely depends on the relation between the resources of $A$ and $S$. The classification of QRF perspectives is summarized in Table \ref{table: Classification of QRF perspectives}, including the ideal and trivial cases that were studied in previous work \cite{Garmier_2025, Castro_Ruiz_2021, Bartlett_2007}.

\begin{table}[ht]
\renewcommand{\arraystretch}{1.5} 
\centering
\begin{tabular}{|c|c||c||c|}
\hline
QRF perspectives & $R_I= \{r : \mathcal{H}_{\kappa(r),S}=\mathcal{H}_S \} $  &  $d_A $ & central region \\ \hline\hline
effectively ideal$^{*}$ & $\sigma_{AS}$   & $=\infty$ & rectangle\\ \hline
partially ideal & $\subsetneq \sigma_{AS} $ $,\neq\varnothing$ & $\geq d_S$ &rectangle\\ \hline
optimal (least partially ideal) & $\{r_0\}$   &  $=d_S$& horizontal line \\ \hline
fully non-ideal & $\varnothing$  & $< d_S$& oblique parallelogram \\ \hline
trivial (most fully non-ideal) & $\varnothing$ & $0$ &oblique line \\ \hline
\end{tabular}\caption{The classification of QRF perspectives with respect to the structure of the algebra generated by relational operators. The double line between columns indicates that the columns rely on different assumptions on $\sigma_A$ and $\sigma_S$. For a totally ordered subgroup $H\subseteq\Sigma$ and a closed interval $\sigma_A\subseteq H$, the second column is equivalent to the third one expressed in terms of the amount of resources $d_A$ with fixed $0<d_S<\infty$, except for the effectively ideal case ($\ast$), which is strictly equivalent to $\sigma_A = a_0+H$ and $d_A=\infty$ is only necessary. The last column also assumes a closed interval $\sigma_S\subseteq H$ and shows that as the resources of the QRF decrease from $d_A\gg d_S$, the central region of the graph of $\kappa$ evolves from a rectangle to an oblique parallelogram.}\label{table: Classification of QRF perspectives}
\end{table}

\section{What do relational operators generate?}\label{sec: What do relational operators generate?}

An immediate puzzle about the partially ideal and fully non-ideal perspectives is that relational operators generate operators that may \emph{not} be \emph{relational} and describe a system whose structure does \emph{not} (fully) resemble that of the system of interest. Firstly, the former occurs because the vector space of relational operators is not an operator algebra in general \cite{Garmier_2025}. The necessary and sufficient condition for the vector space of relational operators to be an operator algebra with respect to a general QRF for an Abelian $G$ is shown in App.~\ref{Proof for Theorem}. Secondly, even if relational operators form an algebra of operators, their algebra may not be isomorphic to that of the system of interest. Both properties of relational operators are studied by the following theorem: 
\begin{theorem}\label{thm 1}

  The perspective of $A$ is effectively ideal if and only if
    \begin{equation}
        \mathcal{A}_{S:A|L}=\mathsf R_{A}[\mathcal{O}_{S}] \cong \mathcal{O}_{S}.
    \end{equation}
The perspective of $A$ is trivial
if and only if
\begin{equation}
 \mathcal{A}_{S:A|L}=\mathsf{R}_{A}[\mathcal{O}_{S}]
= \mathsf{G}_{AS}[\mathcal{O}_{AS}].
\end{equation}

\end{theorem}

The proof is presented in App.~\ref{Proof for Theorem}. The theorem above, however, does not explain what the algebra generated by relational operators describes when the discrepancy \eqref{discrepancy} appears. In general, $\mathcal{A}_{S:A|L} \subseteq \mathsf{G}_{AS}[\mathcal{O}_{AS}]$ by definition. This shows that the operators in $\mathcal{A}_{S:A|L}\backslash \mathsf{R}_A[\mathcal{O}_S]$ are at most $G$-invariant. Nevertheless, it remains open whether this space contains all $G$-invariant non-relational operators or a proper subspace of it. The following theorem proved in App.~\ref{Proof for Theorem} answers our question:
\begin{theorem}\label{thm 2}

 $\kappa$ is injective if and only if
    \begin{equation}\label{relation of theorem}
        \mathcal{A}_{S:A|L}= \mathsf{G}_{AS}[\mathcal{O}_{AS}].
    \end{equation}

\end{theorem}

Ideal QRFs do not satisfy Eq.~\eqref{relation of theorem}, since the reduction function of an ideal QRF is constant. Hence, non-ideality is a necessary condition for Theorem \ref{thm 2} to hold. In addition, the theorem implies that, for non-ideal frames with injective $\kappa$, relational operators are the building blocks of $G$-invariant operators. If we also assume that an internal observer’s inability to use the laboratory frame restricts them to invariant operators \cite{Garmier_2025, Castro_Ruiz_2021, Bartlett_2007}, relational operators are the building blocks of the most general operators that are operationally accessible without using the frame of the laboratory. Therefore, Eq.~\eqref{relation of theorem} hints at the interplay of relationality and invariance: The operator algebra on the left-hand side of \eqref{relation of theorem} is \emph{frame-dependent} in the sense that it refers to a specific QRF relative to which relational operators are defined, whereas the $G$-invariant algebra on the right-hand side is \emph{frame-independent}. The next section addresses in detail the consequences of the two theorems for each class of QRF perspectives.

\section{Accessible Information}\label{sec: Accessible Information}

A non-ideal QRF cannot keep track of orientation perfectly \cite{delaHamette_2020,delaHamette_2021_perspectiveneutral,Castro_Ruiz_2021,Castro-Ruiz_2025,Carette_2023}. It is then natural to suspect that any information accessible from the perspective of an ideal QRF is present in the non-ideal case, just in a restricted or fuzzy manner. In the following, we explore whether the opposite is possible. In particular, we apply Theorems \ref{thm 1} and \ref{thm 2} to clarify the mathematical structure of QRF perspectives and characterize the information they can access. Throughout this section, we consider an observer, Alice, with access to preparations, transformations, and measurements in the algebra generated by relational operators. In Ref.~\cite{ag2026thesis}, it is further discussed how Alice could start from a subset of primitive relational operations and operationally extend her access to the one in the generated algebra.

A natural class of quantum systems $A$ and $S$ to consider are those whose charge spectra are convex. Such a structure arises naturally in systems admitting ladder operators (namely operators that increase or decrease the eigenvalue of an observable by a fixed amount) and it is ubiquitous in quantum mechanics:\footnote{For $G=\mathrm U(1)$, if a creation operator $\hat a^\dagger_S$ satisfies $[\hat N_S,\hat a^\dagger_S]= n\hat a^\dagger_S$ with $n>0$, where $\hat N_S$ is the generator of the group, the creation operator maps eigenstates $\ket{p}_S$ to either $\ket{p+n}_S$ or zero if $p+n\notin \sigma_S$. If the ladder starts at $a_1$ and terminates at $a_2\in \mathbb Z$, the resulting spectrum via iteration is a convex subset $\{a_1,a_1+n,a_1+2n,...,a_2\}$ of the coset $a_1+H$ with $H=n\mathbb Z$.} the creation and annihilation operators of the quantum harmonic oscillator generate its equally spaced energy spectrum, while the angular-momentum raising and lowering operators connect all magnetic quantum numbers within a fixed $j$ multiplet. The convexity condition can therefore be viewed as an algebraic expression of the underlying ladder structure of these quantum systems. To understand the consequences of the previous sections, we thus assume that $\sigma_A$ and $\sigma_S$ are closed intervals\footnote{Our analysis can be analogously extended to the case of open or half-open intervals in $H$. In that case, the optimal perspective ($d_A=d_S$) may, however, not exist. See App.~\ref{app: Proof of Classification of QRF Perspectives} for details.} within a coset of a totally ordered subgroup $H\subseteq \Sigma$. For instance, if $G=\mathrm U(1)$, the charge spectra may be convex in $H = 2 \mathbb Z$, i.e.~of the form $\{a_1,a_1+2,a_1+4,...,a_2\}$. As explained in the introduction, it is natural to assume that Alice's reference frame possesses finite resources, that is $d_A<\infty$. Likewise, the resources of $S$ are also assumed to be $d_S<\infty$. To compare with the ideal limit, we will also allow for $\sigma_A=\Sigma$ and refer to the ideal QRF as the limit of infinite resources.

In App.~\ref{app: Proof of Classification of QRF Perspectives}, we explicitly derive the perspective of such QRFs and analyze the algebra of $S{:}A|A$, depending on $d_A-d_S$. Specifically, we show that $\kappa$ is injective if and only if $d_A\leq d_S$, in addition to Table \ref{table: Classification of QRF perspectives}.

\subsection{Fully Non-Ideal}\label{Fully Non-Ideal}

Theorem \ref{thm 2} directly applies to fully non-ideal perspectives, because the reduction function is injective, as emphasized in the previous paragraph. As a consequence, the system $S{:}A|A$ from a fully non-ideal perspective is the \emph{$G$-invariant system} represented by the algebra of $G$-invariant operators from the perspective of $A$. Using the inverse of the QRF jump, the latter is written as $S{:}A|L=\text{inv}(AS)|L$. This completely explains the discrepancy \eqref{discrepancy} apparent in a fully non-ideal perspective, since every operator of $S{:}A|A$ that is \emph{not relational} is simply any non-relational $G$-invariant operator. However, as the algebra of $G$-invariant operators is the largest algebra considered in most of the QRF frameworks,\footnote{For that reason, in the extra-particle approach, the invariance principle is required to ensure that each QRF perspective is treated on equal footing \cite{Garmier_2025,Castro_Ruiz_2021}.} it is instructive to specify what information is operationally accessible to Alice. First, because the algebra generated by relational operators contains every subspace of operators invariant under the global action of the group, it contains its commutant:
\begin{equation}
    \mathcal{A}_{\overline{S:A}|A} \subseteq \mathcal{A}_{S:A|A}.
\end{equation}
As the commutant includes the set of orthogonal projectors labeled by the total charge, Alice can operationally access the total charge via the algebra generated by relational operators. We analyze this further in Subsection \ref{Measurement of Total Charge}. 

Second, given the structure of $G$-invariant operators, the algebra of $S{:}A|L$ can be written as
\begin{equation}
    \mathcal{A}_{S:A|L} = \mathsf{G}_{AS}[\mathcal{O}_{AS}]_{R_1}\oplus \mathsf{G}_{AS}[\mathcal{O}_{AS}]_{R_2} \oplus \mathsf{G}_{AS}[\mathcal{O}_{AS}]_{R_3},
\end{equation}
where $\mathsf{G}_{AS}[\mathcal{O}_{AS}]_{R_i}$ is the subalgebra of $G$-invariant operators restricted to $r\in R_i$ for $i=1,2,3$ and the exact form of $R_i$ is given in App.~\ref{app: Proof of Classification of QRF Perspectives}. Then, we show in App.~\ref{app: Proof of Isomorphism} that there exists a subalgebra $\mathcal{K}_{S:A|A} \subseteq \mathcal{A}_{S:A|A}$ such that
\begin{equation}\label{subspace isom to A2}
    \mathcal{K}_{S:A|A} \cong \mathcal{O}_A,
\end{equation}
which is consistent with $S$ being able to serve as an ideal QRF restricted to $R_2$, thanks to $d_S>d_A$. As a result, every POVM element $\hat E_A(i)\in \mathcal{O}_A$ has exactly one image $\hat E_{S:A|A}(i)\in \mathcal K_{S:A|A}$ via the above isomorphism. That is, a subset of measurements available to Alice is in one-to-one correspondence with that of an observer with direct access to $A|L$. One may think that this means that Alice can now access absolute information about the reference frame, such as its absolute orientation. This is not the case, because Alice measures the $G$-invariant system $S{:}A|A$, which does not contain $G$-variant quantities like absolute orientation.
Rather, $S{:}A|A$ contains a system which is \emph{merely isomorphic} to and \emph{not equal} to $A|L$.

Third, analogous to the relation \eqref{subspace isom to A2}, if the system of interest is composed of other quantum systems that can serve as reference frames, e.g.~$\mathcal{H}_S = \mathcal{H}_B \otimes \mathcal{H}_{Q}$, by the definition of $\mathsf{G}_{AS}[\mathcal{O}_{AS}]$, $\mathcal{A}_{S:A|L}$ contains \emph{all} the algebras generated by operators relationalized with each of those QRFs, e.g.~with respect to $B$.

Nevertheless, the very limited resources of $A$ result in a loss of information about the system of interest. Specifically, from a fully non-ideal perspective, $\kappa(r)\subsetneq \sigma_S$ for every $r$. Thus, the vector space of relational operators is not isomorphic to the algebra of $S|L$. Because of $\mathsf{R}_A[\mathsf{G}_{S}[\mathcal{O}_S]] = \mathrm{id}_{A}\otimes \mathsf{G}_S[\mathcal{O}_S]$, the loss of information originates from the \emph{loss of coherence} in the charge basis. Note that the coherence allowed in $S{:}A|A$ is upper-bounded by the amount of resources of the QRF. In conclusion, when an observer describes the system of interest \emph{relationally}, there is a \emph{loss of coherence}.

This picture is consistent with the perspective of a trivial QRF, which has no resources. If the QRF is trivial, the relationalization map is the $G$-twirl \cite{Garmier_2025}. This simply entails that only the $G$-invariant information about the system of interest survives after its relationalization and is equivalent to having no reference frame at all \cite{Bartlett_2007}. Analogously, if the QRF has non-zero, yet fewer resources than the system of interest, then the relationalization map can be interpreted as a \enquote{partial} $G$-twirl, since the relationalization of $S|L$ generates the $G$-twirl on $AS|L$. Then, $\mathsf{G}_{AS}[\ket{e}\bra{e}_A\otimes \mathcal{O}_S]$ generates $\mathsf{G}_{AS}[\mathcal{O}_{A}\otimes \mathcal{O}_{S}]$, which are equal in the absence of QRF resources.

In summary, from a fully non-ideal perspective, an observer can operationally access \emph{any $G$-invariant information}, together with partial quantum information about the system of interest. A fully non-ideal perspective therefore exhibits two competing effects: a gain of $G$-invariant information and a loss of information about the system of interest. Their balance can be roughly quantified by the dimensions of the relevant operator spaces. Depending on $d_A$ and $d_S$, the total effect of relationalization and the generation of non-relational operators may even amount to a net gain in accessible information \cite{ag2026thesis}. This runs counter to the intuition that a QRF with fewer resources than the system must provide access to less information than an ideal QRF.

\subsection{Partially Ideal}

From a partially ideal perspective, the reduction function is constant for some total charge and equal to the spectrum of the system of interest. As a result, every operator supported on the central region with $r\in R_2=R_I$ is unitarily equivalent to an operator of $S|L$:
\begin{equation}\label{eq: 20}
    \mathcal{A}_{S:A|A}^{R_2}\cong \mathcal{O}_S.
\end{equation}
In addition, $\mathsf{R}_A[\mathcal{O}_S]$ and $\mathcal{O}_S$ have equal dimensions. However, $\mathsf{R}_A[\mathcal{O}_S]$ is not an algebra of operators, and the relational information is not the same in every total-charge sector, due to the direct sum over $k$.
This does not occur if $A$ is effectively ideal because there the direct sum over $k$ contains a single summand.

On the one hand, partial ideality implies that the reduction function is not injective on $\sigma_{AS}$, assuming $d_A\neq d_S$. On the other hand, partial ideality in $R_2$ is the complement of partial non-ideality in $\sigma_{AS} \backslash R_2$. That is, given the structure of $\sigma_A$ and $\sigma_S$, for $r\in R_1 \cup R_3$ every $\kappa(r)\in \kappa(\sigma_{AS})$ corresponds to exactly one $r$-sector. Therefore, Theorem \ref{thm 2} still applies for operators restricted to $r\in R_1 \cup R_3$:\footnote{In fact, this follows from the more general theorem in App.~\ref{Proof for Theorem} for operators restricted to subsets of total charges.} 
\begin{equation}\label{A:B|B_R1}
   \mathcal{A}_{S:A|L}^{R_1} = \mathsf{G}_{AS}[\mathcal{O}_{AS}]^{R_1} \qquad \text{and} \qquad \mathcal{A}_{S:A|L}^{R_3} = \mathsf{G}_{AS}[\mathcal{O}_{AS}]^{R_3}.
\end{equation}
Hence, relational operators supported on the triangular regions with total momenta in $R_1 \cup R_3$ generate every $G$-invariant operator supported on these regions. Consequently, from a partially ideal perspective, an observer can access \emph{partial} information about $\text{inv}(AS)|L$, while the system's coherence is preserved in contrast with the fully non-ideal case. Thus, from a partially ideal perspective, there is always a net information gain. Note that if the QRF has a semi-bounded charge spectrum, the triangle in the unbounded direction of the spectrum disappears, e.g.~$\sigma_S=[0,1]$ and $ \sigma_A = [2,\infty) \Rightarrow R_2 = [3,\infty)$ and $R_3 = \varnothing$, so the upper triangle
is absent.

As the QRF resources decrease, $A$'s perspective evolves from nearly ideal toward fully non-ideal, passing through the intermediate case $d_A=d_S$. In this case, the reduction function is injective, since the central rectangle of constant reduced spectrum collapses to a line segment. Then, Theorem \ref{thm 2} applies to this perspective as well. As a consequence, from that perspective, the features of the partially ideal and fully non-ideal perspectives are jointly exhibited:
\begin{equation}\label{eq: advantages of optimal per}
    \mathcal{A}_{S:A|L} = \mathsf{G}_{AS}[\mathcal{O}_{AS}] \qquad \textit{and} \qquad \exists\; r_0\in \sigma_{AS}:\; \mathcal{A}_{S:A|L}^{\{r_0\}}\cong \mathcal{O}_S .
\end{equation}
From an operational standpoint, this is the unique case in which an observer using a QRF can access the same types of information accessible to an observer with a trivial QRF and to one with an ideal QRF. It is for this reason that we call the least partially ideal perspective \emph{optimal}.

\subsection{Measurement of Total Charge}\label{Measurement of Total Charge}

An important advantage of non-ideal QRFs is the accessibility of the total charge from internal perspectives. As argued in the previous subsections, from a fully non-ideal or optimal perspective, an observer can access the total charge via operators generated by relational ones. In particular, the total charge can be directly measured by $\{\hat \Pi_{r}^{|A}\in\mathcal{A}_{S:A|A}\;|\; r\in \sigma_{AS}\}$, where
\begin{equation}\label{projmeasurement of r}
    \hat \Pi_r^{|A}:= \ket{r}\bra{r}_{X} \otimes \hat{\mathrm{id}}_{\kappa(r),S}
\end{equation}
and
\begin{equation}
    \sum_{r\in \sigma_{AS}}  \hat \Pi_r^{|A}= \sum_{r\in \sigma_{AS}} \hat{\mathrm{id}}_{r,X} \otimes \hat{\mathrm{id}}_{\kappa(r),S} =\mathsf{V}^{\to A}\left[ \hat{\mathrm{id}}_{A}\otimes \hat{\mathrm{id}}_{S}\right].
\end{equation}
In addition, given an injective $\kappa$,
\begin{equation}
    \mathcal{A}_{\overline{S:A}|A}\subseteq \mathcal{A}_{S:A|A} \; \Longleftrightarrow \; \mathcal{Z}_{S:A|A}= \mathcal{A}_{\overline{S:A}|A},
\end{equation}
where the center of $\mathcal{A}_{S:A|A}$ is defined as
\begin{equation}
    \mathcal{Z}_{S:A|A} := \mathcal{A}_{S:A|A} \cap \mathcal{A}_{\overline{S:A}|A}.
\end{equation}
By definition, $\mathcal{Z}_{S:A|A}$ is the subalgebra of $G$-invariant operators that commute with every operator in the algebra generated by relational operators. As a result, the center is the algebra of classical observables. The center thus contains the orthogonal projectors \eqref{projmeasurement of r} in the fully non-ideal and optimal cases. Therefore, if the reduction function is injective, the total charge value is a classical random variable and the central projections \eqref{projmeasurement of r} correspond to perfectly distinguishable outcomes under measurements restricted to $\mathcal{A}_{S:A|A}$.

On the contrary, for effectively ideal QRFs, a measurement of $r$ is not accessible via the algebra of $S{:}A|A$, due to  $\mathcal{A}_{S:A|L} = \mathsf{R}_A[\mathcal{O}_S]\cong \mathcal{O}_S$. That is, the algebra has a \emph{trivial} center. An intermediate situation is that of a partially ideal QRF perspective:
\begin{equation}
    \mathcal{Z}_{S:A|A}=\mathcal{A}_{\overline{S:A}|A}^{R_1}\oplus \left( \bigoplus_{r\in R_2} \hat{\mathrm{id}}_{r,X}\right) \otimes \hat{\mathrm{id}}_{S} \oplus \mathcal{A}_{\overline{S:A}|A}^{R_3}.
\end{equation}
In this case, the total charge is a classical random variable in $R_1\cup R_3$. Its measurement is defined by the projectors \eqref{projmeasurement of r} for $r\in R_1\cup R_3 $ as well as the coarse-grained element
\begin{equation}
    \hat{\Pi}_{R_2}^{|A}:=\sum_{r\in R_2}\ket{r}\bra{r}_{X} \otimes \hat{\mathrm{id}}_{\kappa(r),S}\in  \mathcal{A}_{S:A|A}.
\end{equation}
That is, the ideality, which is present in $R_2$, transforms the measurement of the total charge \eqref{projmeasurement of r} into a \emph{coarse-grained} measurement. The more resources $A$ has relative to $S$, the more coarse-grained the measurement is. In the limit of infinite resources, the measurement is so \enquote{imperfect} that it does not resolve any information about the total charge. This picture also clarifies the physical meaning of the commutant, which is often called the extra particle, in the case of non-ideal QRFs: from the optimal and fully non-ideal perspectives, the extra particle can be thought of as part of the system $S{:}A|A$.

The measurement of the total charge described by Eq.~\eqref{projmeasurement of r} does not specify how the measurement is performed on the systems $A|L$ and $S|L$. To investigate this, we observe that the projector (\ref{projmeasurement of r}) is transformed in $L$'s perspective to
\begin{equation}\label{projmeasurement of r from L}
    \hat{\Pi}^{|L}_r := (\mathsf{V}^{\to A})^{-1} [\hat{\Pi}_r^{|A}]
    = \sum_{p\in \kappa(r)} \ket{r-p}\bra{r-p}_A \otimes \ket{p}\bra{p}_S
    = \sum_{\substack{p_A\in\sigma_A,\, p_S\in\sigma_S \\ p_A+p_S=r}}      \ket{p_A}\bra{p_A}_A \otimes \ket{p_S}\bra{p_S}_S.
\end{equation}
Thus, at the level of measurement statistics, the measurement of the total charge from the perspective of $L$ can be operationally obtained by performing the joint charge measurement $\{\ket{p_A}\bra{p_A}_A \otimes \ket{p_S}\bra{p_S}_S \;|\; (p_A, p_S) \in \sigma_A \times \sigma_S\}$ on $A$ and $S$ and coarse-graining over all pairs $(p_A, p_S)$ with $p_A + p_S = r$. In addition, from fully non-ideal and optimal perspectives, the individual charge observables are both accessible to Alice, since they lie in the algebra generated by relational operators. Hence, Alice's total-charge measurement yields the same outcome probabilities as (i) measuring $\mathsf{V}^{\to A}[\hat{p}_A \otimes \hat{\mathrm{id}}_S]$, (ii) measuring $\mathsf{V}^{\to A}[\hat{\mathrm{id}}_A \otimes \hat{p}_S]$, and (iii) retaining their sum $r = p_A + p_S$ while discarding the individual outcomes $(p_A, p_S)$ (note that, unlike the projective measurement~\eqref{projmeasurement of r}, measuring $p_A$ and $p_S$ separately also decoheres superpositions within each fixed-$r$ sector).

The measurement of the total charge from the perspective of ideal QRFs was recently studied in Refs.~\cite{delahamette2025accessibility, doat2026}. In particular, a game for the accessibility of the total charge in the perspective-neutral approach was proposed in Ref.~\cite{delahamette2025accessibility}. The authors also discussed that the total charge is accessible in the context of the extra-particle approach, assuming that the observer has access to all $G$-invariant observables. Our work shows that the game can be generalized to non-ideal QRFs, accessing the total charge from fully non-ideal and optimal perspectives. Then, Alice wins the game more \enquote{economically}, since it requires (i) fewer QRF resources than an ideal QRF $(d_A\leq d_S)$ and (ii) relational operators and the algebra they generate. The second \enquote{resource} may imply fewer operations by Alice provided that the measurement \eqref{projmeasurement of r} (or its equivalent) could be the composition of relational instruments, as explained in Subs.~\ref{subsec: Interpretation of Information Gain}.\footnote{The generalization of the accessibility game to non-ideal QRFs and more general scenarios in the extra-particle approach were analyzed in Ref.~\cite{ag2026thesis}.} If $d_A=d_S<\infty$, Alice can additionally access any properties of $S$ as an observer with an ideal QRF in the sense that she can post-select on $r=r_0$ after the measurement of the total charge and measure the system isomorphic to $S$ thanks to Eq.~\eqref{eq: advantages of optimal per}. This further emphasizes the operational advantage of optimal QRF perspectives over all other perspectives.

\subsection{Interpretation of Information Gain}\label{subsec: Interpretation of Information Gain}

Now we provide an interpretation of the information gain from partially ideal and fully non-ideal QRF perspectives. Let us first understand how the information gain arises from a mathematical viewpoint. In general, the vector space of relational operators $\mathsf R_A[\mathcal O_S]$ is closed under complex linear combinations as well as Hermitian transposition and contains the identity, since the relationalization map is linear, adjoint-preserving, and unital. Nevertheless, this vector space may not be closed under operator multiplication. As a result, $\mathsf R_A[\mathcal O_S]$ is an operator algebra if and only if it is closed under operator multiplication.\footnote{In the perspective-neutral approach \cite{Vanrietvelde_2018a, Hoehn_2019_trinity, delaHamette_2021_perspectiveneutral}, relational operators do form an operator algebra in the non-ideal case, since the vector space of relational operators is closed under operator multiplication on the physical Hilbert space \cite{delaHamette_2021_perspectiveneutral}.} We provide the necessary and sufficient condition on the resources of the systems for that to hold in App.~\ref{Proof for Theorem}.

For concreteness, from Eq.~\eqref{relational operator 1}, we analyze the product of two relational operators decomposed as
\begin{equation}\label{product1}
    \hat{F}_{S:A|A}\hat{G}_{S:A|A}
=
\sum_{r\in \sigma_{AS}}\sum_{p\in \kappa(r)}\sum_{p'\in \kappa(r)}
|r\rangle\langle r|_{X} \otimes \Big(\sum_{q\in \kappa(r)} f_{p,q}g_{q,p'}\Big)
\,|p\rangle\langle p'|_S,
\end{equation}
where $\hat{f}_S, \hat{g}_S \in \mathcal{O}_S$. Consequently, the matrix elements of the product are generally labeled by $\kappa(r)$ as follows:
\begin{equation}\label{hk(r)}
    h_{p,p'}^{\kappa(r)}:=\sum_{q\in \kappa(r)} f_{p,q}g_{q,p'} \quad \forall \; r \in \sigma_{AS}
\end{equation}
for every $p,p'\in \kappa(r)$. The operator product is relational if and only if its matrix elements are those of a relational operator.\footnote{More rigorously, each matrix element of the product labeled by $p,p'\in \sigma_S$ should be supported on $R(p,p')=\{r : p,p'\in \kappa(r)\}$, as shown in App.~\ref{Proof for Theorem}.} As discussed in the previous subsections, from partially ideal and fully non-ideal perspectives, there exists $\sigma\subseteq \sigma_{AS}$, e.g.~$\sigma=R_3$, such that $\kappa(r)\subsetneq \sigma_S$ and $\kappa$ is injective for all $r\in \sigma$. Then, for those total charges, the label $\kappa(r)$ of the matrix elements of the product can be equivalently replaced by $r$. In other words, the multiplication of such relational operators induces an explicit $r$-dependence in the matrix elements and cancels the typical spread of relational operators over multiple $r$-sectors. As a result, the product of such relational operators is generally \emph{not} a relational operator.\footnote{If the relational operators are diagonal, the $r$-dependence disappears and their product is relational. This is expected, because the subspace $\mathsf{R}_A[\mathsf{G}_S[\mathcal{O}_S]]$ is an operator algebra for any QRF. This also explains the reason $\mathsf{R}_A[\mathcal{O}_S]$ with a trivial QRF is an operator algebra.} More precisely, we introduce
\begin{equation}
    H^{r}_{p,p'}:=\sum_{q\in\sigma_S\backslash \kappa(r)} f_{p,q} g_{q,p'}
\end{equation}
so that
\begin{equation}\label{h(r)}
    h^{r}_{p,p'} = \sum_{q\in \sigma_S} f_{p,q}g_{q,p'} -H^{r}_{p,p'} \quad \forall \; r\in \sigma.
\end{equation}
Recall that $\kappa$ is injective on $\sigma$ and we thus write $h^r_{p,p'}$ instead of $h^{\kappa(r)}_{p,p'}$.
Essentially, $H^{r}_{p,p'}$ constitutes an additional contribution to the matrix elements of the operator product, thereby introducing an explicit $r$-dependence into $h^{r}_{p,p'}$.\footnote{Note that the matrix elements of a relational operator
(e.g.\ $f_{p,p'}$ of $\hat F_{S:A|A}$) also depend on $r$,
but only \emph{implicitly}: in the relational case, $\kappa(r)$ determines the allowed range of $p$ and $p'$, while in the case of a product of relational operators,
$\kappa(r)$ also limits that range, but $r$ furthermore shows up as an explicit dependence in $h^r_{p,p'}$.}
Intuitively, the product \eqref{h(r)} generally contains more information about the total charge than the individual relational operators. This new dependence on the total charge signals the $G$-invariant information gain.

Which total charge sectors a given product of relational operators distinguishes depends on the relational operators, whereas the algebra $\mathcal A_{S:A|A}$ distinguishes all those total-charge sectors wherever $\kappa$ is injective. In particular, the $r$-dependence of the product becomes more non-trivial the more relational operators participate in it. Eventually, such products (and their linear combinations) generate operators of the form
\begin{equation}\label{generated product1}
  \hat{M}_{S:A|A} =\sum_{r\in\sigma_{AS}}\sum_{p,p'\in \kappa(r)}  m_{p,p'}^{\kappa(r)}\ket{r}\bra{r}_{X} \otimes \ket{p}\bra{p'}_S,
\end{equation}
where the matrix elements of the operator can be labeled by $r$ instead of $\kappa(r)$ on the set $\{r
\in \sigma_{AS} \;|\; \nexists\; r' \in \sigma_{AS}\setminus\{r\}: \kappa(r) =
\kappa(r')\}$, and they can be assumed to be functions of (the matrix elements of) some relational operators analogous to those in Eq.~\eqref{h(r)}. Then, in the partially ideal and fully non-ideal classes of QRF perspectives, if a set of relational operators represents a quantum instrument, applied by an observer (Alice) equipped with the QRF $A$, certain products of these relational operators,\footnote{This possibility and its implications were explored more generally in Ref.~\cite{ag2026thesis}.} such as the product of the adjoint of a relational operator with itself, may represent a $G$-invariant measurement with POVM elements of the form of $\hat{M}_{S:A|A}$. In that case, Alice may have (possibly indirect) access to the $G$-invariant measurement, extracting additional information which is inaccessible via a single reltum Physics (quanational measurement.

This allows us to understand the gain of $G$-invariant information as the consequence of an underlying dynamical phenomenon. More specifically, the induced measurement on $S{:}A|A$ can also be understood as a \emph{joint measurement} \emph{on} $A$ \emph{and} $S$ from the perspective of the laboratory:
\begin{equation}\label{generated product2}
   \hat{M}_{S:A|L} :=\left(\mathsf{V}^{\to A}\right)^{-1}[\hat M_{S:A|A}]=\sum_{r\in\sigma_{AS}}\sum_{p,p'\in \kappa(r)}  m_{p,p'}^{\kappa(r)}\ket{r-p}\bra{r-p'}_{A} \otimes \ket{p}\bra{p'}_S,
\end{equation}
where the labels of the measurement outcomes are omitted. Therefore, the joint measurement disturbs both systems from the perspective of $L$ and we may interpret the information gain as a consequence of the back-reaction of $S$ onto $A$ caused by the joint measurement. In fact, this back-reaction is also present after a relational measurement, but a single measurement is not sufficient to probe its effect such that Alice can infer the information gain. A subsequent measurement is thus necessary.\footnote{This indicates that POVM elements of the form in Eq.~\eqref{generated product2} capture the memory of the back-reaction accumulated after Alice relationally applied any quantum instrument.} In the rest of the section, we will demonstrate the link between information gain and back-reaction through two examples.

\medskip
The phenomenon of back-reaction is clearly illustrated by a momentum translation relative to a non-ideal QRF. Suppose Alice wants to apply a momentum translation on a system $S$ by $p \in \sigma_S$. However, suppose that she loses access to the laboratory frame and is operationally restricted to relational operations with respect to a QRF $A$ with finite resources. This setting assumes that $A$ is a QRF with momentum spectrum $\sigma_A=  [a_1,a_2]\subseteq\mathbb R$, and $S$ carries the left-regular representation of the group to define a self-adjoint position operator $\hat{x}_{S}$, which generates momentum translations. That is, a momentum translation of $S$ from the perspective of $L$ is described by the unitary operator $\hat T_{S}(p):=\exp(ip \hat{x}_{S})$. Given the restriction on her accessible operations, Alice uses $A$ as a reference frame to apply a momentum translation on $S$ by $p \in \sigma_S$ and she describes her action relationally as $\mathsf{V}^{\to A}\circ\mathsf{R}_A[\hat T_S(p)]=:\hat{T}_{S:A|A}(p)$. However, the relational momentum translation may be \emph{non-unitary}, due to the non-closure under multiplication of relational operators:
\begin{equation}
    \hat{T}_{S:A|A}(p)^{\dagger} \hat{T}_{S:A|A}(p) = \mathsf{V}^{\to A}[\mathsf{R}_A[\hat T_S(p)]^{\dagger}\mathsf{R}_A[\hat T_S(p)]]= \mathsf{V}^{\to A}[\hat{\pi}_{A}(p)\otimes \hat{\mathrm{id}}_{S}],
\end{equation}
where, without loss of generality, we assumed that $p>0$ such that
\begin{equation}\label{explicit expression}
\mathsf{R}_{A}[\hat{T}_S(p)]=\left(\int_{a_1+p}^{a_2} dk \;\ket{k-p}\bra{k}_A \right)\otimes \hat{T}_S(p)
\end{equation}
and
\begin{equation}\label{def of truncated projector}
    \hat{\pi}_{A}(p)\otimes \hat{\mathrm{id}}_{S}=\int_{a_1+p}^{a_2}dk\; \ket{k}\bra{k}_A\otimes \hat{\mathrm{id}}_{S} \notin\mathsf{R}_A[\mathcal{O}_S].
\end{equation}
Therefore, this suggests that a momentum translation in the presence of finite resources is more generally represented by a quantum instrument  $\{\mathsf{T}^{|A}_p, \mathsf{F}^{|A}_p\}$, where $\mathsf{T}^{|A}_p$ represents the successful momentum translation from the perspective of $A$ and $\mathsf{F}^{|A}_p$ corresponds to the failure of the translation. As back-reaction is explained from $L$'s perspective, we describe Alice's actions on $S{:}A|A$ from the perspective of $L$ via the
unitarily equivalent translation applied on $S$ relationalized with $A$:
\begin{equation}\label{relational operation from L}
    \mathsf{T}^{|L}_p [\;\cdot\;]:=\mathsf{R}_{A}[\hat{T}_S(p)][\;\cdot\;]\mathsf{R}_{A}[\hat{T}_S(p)]^{\dagger}.
\end{equation} 
Thus, Alice completes her task with success probability, given the initial state $\hat \rho_{S:A|A}$,
\begin{equation}\label{prob of relational translation by p}
    P_{\text{succ}}:=P(p|\hat \rho_{S:A|A} )=\mathrm{tr}\left( \mathsf{T}^{|A}_p[\hat \rho_{S:A|A}  ]\right)=\mathrm{tr}\left( \mathsf{T}^{|L}_p[\hat \rho_{S:A|L}  ]\right)=\mathrm{tr}\left(\hat{\pi}_{A} (p) \hat \rho_{A}\right)\leq 1,
\end{equation}
where $\hat \rho_{A}=\mathrm{tr}_S(\hat{\rho}_{S:A|L})$. If Alice had access to a reference frame with infinite resources, such as $L$ or an ideal QRF ($a_1\to- \infty$ and $a_2\to \infty$), she would be certain that the system is translated. In contrast, due to the finite resources of the QRF, this momentum translation may not be deterministic.\footnote{It is worthwhile to mention that if the Hamiltonian of $S$ depends on the position operator, its time evolution with respect to $A$ will not be unitary. This is because the Hamiltonian of $S$ will not commute with the local action of the group in that case. For example, if the system of interest is a quantum harmonic oscillator, its time evolution with respect to a non-ideal QRF will not be unitary.} The success probability shows that the relational momentum translation is operationally equivalent to a coarse-grained measurement on the QRF. Namely, the QRF acts as a polarizer, since the induced measurement answers whether the QRF has momentum in $[a_1+p,a_2]$. This provides additional information to Alice that is \emph{not relational}, since the measurement is described by a $G$-invariant non-relational PVM, which is a specific instance of the measurement in Eq.~\eqref{generated product2}. Therefore, due to the \emph{finite resources} of the QRF, the application of a relational operation \emph{kicks back the QRF}, resulting in a gain of information. This can be seen as a concrete example of the back-reaction which was conceptually argued for in \cite{Garmier_2025}.

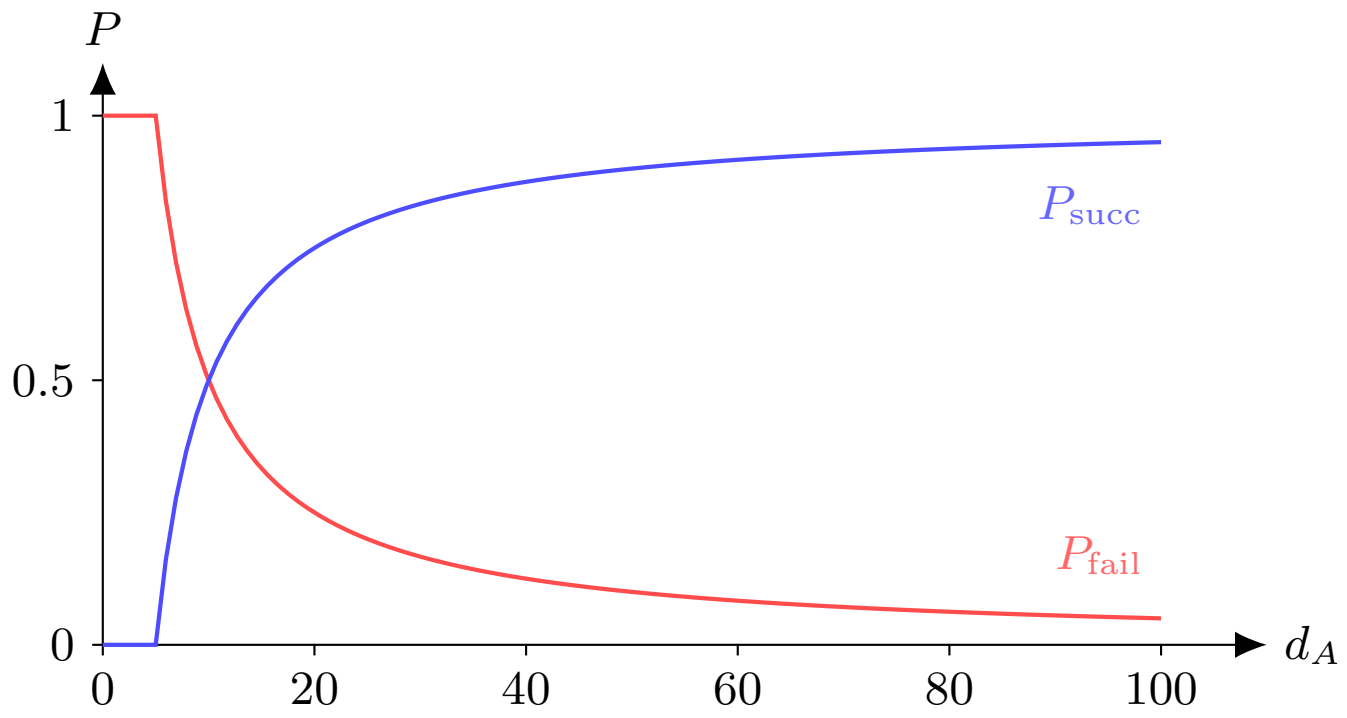
\begin{figure}[!ht]
\centering
\begin{tikzpicture}[x=3.5cm,y=3.5cm]
    \draw[<->] (0,1.1) node[above] {$P$} -- (0,0) -- (2.2,0) node[right] {$d_A$};

    \node[below left,blue!60!white] at (2,0.9) {$P_\text{succ}$};
    \node[above left,red!60!white] at (2,0.1) {$P_\text{fail}$};

    \foreach \x in {0,20,...,100}{
        \draw[] (\x/50,0) -- ++(0,-2pt) node[below] {$\x$};
    };
    \foreach \y in {0,0.5,1}{
        \draw[] (0,\y) -- ++(-2pt,0) node[left] {$\y$};
    };
    
    \draw[thick,red!70!white] (0,1) -- (5/50,1) -- plot[thick,red!60!white,domain=5:100,samples=100] ({\x/50},{5.0/\x});
    \draw[thick,blue!70!white] (0,0) -- (5/50,0) -- plot[thick,blue!60!white,domain=5:100,samples=100] ({\x/50.0},{1.0-5.0/\x});
\end{tikzpicture}

\caption{The success probability for the relational momentum translation by $p=5$ in Eq.~\eqref{prob given relational state} as a function of the amount of resources of the QRF $d_A$.}\label{Probability of relational mom trans}
\end{figure}

Moreover, Alice can obtain further information about the QRF. Given the operational restrictions of Alice, we assume that Alice assigns a state $\hat \rho_{S{:}A|A}\in \mathsf{V}^{\to A}\circ \mathsf R_A[\mathcal{O}_{S}]$. Subsequently, Alice can perform a relational momentum translation by $p$ and obtain the success probability\footnote{To apply the quantum instrument, Alice may couple the system $S{:}A|A$ to an ancilla, on which the group may act trivially, and measure it with outcomes $0$ and $1$ to keep track of the successful and failed translations. In contrast with Ref.~\cite{castroruiz2026}, we do not consider a single copy of the state of the QRF, but the quantum instrument requires repeated preparations of the state of $S{:}A|A$, which can be interpreted from the perspective of $L$ as repeated preparations of the QRF and the rest.}
\begin{equation}\label{prob given relational state}
    P_{\text{succ}}= \max\!\left(0,\, 1 - \frac{p}{d_A}\right),
\end{equation}
which is derived in App.~\ref{app: Success Probability of Relational Momentum Translation} and is depicted in Fig.~\ref{Probability of relational mom trans}. As a result, Alice can infer $d_A$, which quantifies the resources of the reference frame. In fact, Alice can deduce whether the reference frame is ideal or not without obtaining the success probability, because, based on Eq.~\eqref{prob given relational state}, the momentum translation is successful with certainty if and only if the QRF is ideal. In other words, this does not require obtaining the probabilities of the quantum instrument, since a single recorded failure is conclusive. Specifically, the protocol is: (i) prepare the initial state $\hat \rho_{S{:}A|A}$ and an ancilla $M$ in a ready state $\ket{0}_M$, (ii) couple $S{:}A|A$ and $M$ via a unitary interaction consistent with the Stinespring dilation of the channel given by the quantum instrument, (iii) measure the ancilla in the basis $\{\ket{0}_M,\ket{1}_M\}$ and record the outcome, where $0$ corresponds to the failure of the translation, and (iv) repeat sufficiently many times, according to some hypothesis testing analysis, unless the outcome $0$ is recorded.

As expected, the success probability \eqref{prob given relational state} approaches one for $d_A \gg p$. This regime of resources is consistent with ordinary quantum experiments, where the observed system is fully characterized using experimental devices with far more resources than the observed system. On the contrary, the probability vanishes for $d_A<p$, since the reference frame lacks the required resources for the momentum translation of $S$. The latter together with the explicit expression \eqref{explicit expression} suggests that $A$ could be interpreted as a charge reservoir incorporated into the experimental device that implements the translation of $S$: on the successful branch, the QRF loses $p$ units of charge and the system gains $p$. We could thus imagine non-ideal QRFs as part of the experimental devices in Alice's laboratory, generalizing standard experimental devices to the regime of finite resources.

\medskip
Another instance of the information gain as a consequence of back-reaction is the sequential measurement of time relative to a \emph{quantum clock} \cite{Salecker1958,Peres1980}, which is presented in more detail in App.~\ref{app: Sequential Relational Temporal Measurement}. Alice's task is to measure the time of a system $S$ relative to a temporal QRF $A$. We assume $G=\mathrm U(1)$ and energy spectra $\sigma_A=[a_1,a_2]_{\mathbb Z}$ and $\sigma_S=[s_1,s_2]_{\mathbb Z}$. One could think of $A$ and $S$ as quantum clocks with equally spaced energy levels. From the perspective of $A$, the relational measurement of time can be defined by the temporal POVM elements:
\begin{equation*}
        \hat{M}_{S:A|A}(t):=\mathsf{V}^{\to A} \circ \mathsf{R}_A[\ket{t}\bra{t}_S]=\sum_{r\in \sigma_{AS}}\ket{r}\bra{r}_{X}\otimes \hat{M}_{\kappa(r),S}(t) \quad \forall \; t\in[0,2\pi),
\end{equation*}
where $\hat{M}_{\kappa(r),S} (t) := \hat{\pi}_{\kappa(r),S}\ket{t}\bra{t}_S\hat{\pi}_{\kappa(r),S}$. To shorten the expressions, we drop the subscript $S{:}A|A$ and describe every operation from $A$'s perspective. Considering the Lüders instrument \cite{NielsenChuang2010,Lueders1950}, Alice performs the first measurement, given the state $\hat{\rho}$, and the post-measurement state of the outcome $t$ is $\mathsf{M}(t)[\hat{\rho}]$, which is represented by the square root of the respective POVM element. After Alice performs the relational measurement twice, the probability having obtained $t'$, given that the first outcome was $t$, is
\begin{equation*}
    P(t'|t)=\frac{\mathrm{tr}(\hat{M}(t')\mathsf{M}(t)[\hat{\rho}])}{\mathrm{tr}(\hat{M}(t)\hat{\rho})}=\frac{\mathrm{tr}\left(\hat{A}(t,t')\hat{\rho}\right)}{\mathrm{tr}(\hat{M}(t)\hat{\rho})},
\end{equation*}
where
\begin{equation}
    \hat{A}(t,t'):= \sqrt{\hat{M}(t)} \, \hat{M}(t')\,\sqrt{\hat{M}(t)} = \frac{1}{2\pi} \sum_{r\in \sigma_{AS}}\ket{r}\bra{r}_{X}\otimes \frac{\sin^2\left(|\kappa(r)|\frac{t'-t}{2}\right)}{|\kappa(r)|\sin^2\left(\frac{t'-t}{2}\right)}\hat{M}_{\kappa(r), S}(t).
\end{equation}
Two successive relational measurements then correspond to a single measurement whose possible outcomes are the pairs $(t,t')\in G\times G$ and POVM elements $\hat{A}(t,t')$ given the initial state $\hat{\rho}$. If the perspective of $A$ is not effectively ideal, these POVM elements are not relational, because the function of $t-t'$ in $\hat{A}(t,t')$ varies with $r$ through $|\kappa(r)|$ for $r\in R_1 \cup R_3$. Physically, this is a consequence of the back-reaction induced by the non-projective measurement on the QRF and the system of interest from $L$'s perspective. Hence, these POVM elements define a more general $G$-invariant measurement. On the contrary, if $A$ is an ideal clock, $|\kappa(r)|=d_S+1$ and no non-relational information can be inferred after the second measurement, as the POVM elements of the induced measurement are relational.

\medskip

To conclude, the gain of information from partially ideal and fully non-ideal perspectives can be interpreted as a consequence of the back-reaction caused by relational operations applied by an observer equipped with the QRF.

\section{Discussion and Outlook}

\label{sec: Discussion and Outlook}

We have categorized the perspectives of QRFs for Abelian symmetry groups by the structure of the algebra generated by relational operators, resulting in three distinct classes: the effectively ideal, partially ideal, and fully non-ideal ones. What is usually referred to as an ideal QRF in the literature (e.g.\ \cite{Bartlett_2007,delaHamette_2020,delaHamette_2021_perspectiveneutral,Castro_Ruiz_2021,Carette_2023}) is a special case of an effectively ideal one, while all other QRFs are usually called non-ideal. Our classification hence refines non-ideality further. We equivalently expressed our classification in terms of the resources of the QRF and the system of interest, which are represented by their charge spectra. Accordingly, we have characterized the information encoded in the operators generated by relational operators for each class of QRF perspectives, assuming an observer can access any measurement with POVM elements in the generated algebra. We initially proved for any Abelian symmetry group that the effectively ideal class of perspectives is the unique case in which the vector space of relational operators is an operator algebra and isomorphic to the algebra of the system of interest (Theorem~\ref{thm 1}). As a result, from those perspectives, an observer can operationally obtain \emph{relational information}, describing a system whose structure is identical to that of the system of interest.

For QRFs with convex spectra, that is, QRFs with convex sets of charges in a totally ordered group, such as QRFs for the group of spatial translations, the QRF of an effectively ideal perspective has infinite resources. Once the resources of the QRF become finite, but equal to or greater than the resources of the system of interest, the perspective is partially ideal. In that case, there still exists a subalgebra of operators isomorphic to the algebra of relational operators from an effectively ideal perspective. However, this subalgebra is restricted to a proper subset of total charges and contains operators that are not relational. Intuitively, the QRF still resolves all degrees of freedom of the system, but only for some total-charge sectors (as opposed to an ideal QRF), since it has more resources than the system of interest, albeit a finite amount. In fact, the more resources the QRF has compared to the system, the more sectors are isomorphic to the system. For the remaining sectors, the observer can obtain information that is \emph{not relational} and is described by any $G$-invariant operators restricted to those sectors, since the relational operators do not form an operator algebra anymore. As a result, the observer can access more general information that was not present in the effectively ideal case, providing an operational advantage in certain tasks. If the QRF has fewer resources than the system, the observer has access to any $G$-invariant information, since the algebra generated by relational operators reaches the largest algebra that is invariant under the global action of the group (Theorem~\ref{thm 2}). This corresponds to a fully non-ideal perspective. Nevertheless, from such a perspective, the coherence in the charge basis of the system of interest is partially (or fully) destroyed. In fact, if the resources of the systems are equal, an intermediate case may also exist that exhibits both phenomena. This renders such a partially ideal perspective optimal from an informational standpoint. Non-ideality is therefore a property of the pair of QRF and system of interest rather than of the QRF alone: the same QRF can provide a partially ideal perspective on one system and a fully non-ideal perspective on another. This refines the usual distinction between ideal and non-ideal QRFs.

An important consequence of the information gain in the fully non-ideal and optimal cases is that the observer can measure the total charge, which is impossible with an ideal QRF. This measurement is described by PVM elements given only by linear combinations of products of relational operators. As the resources of the QRF increase beyond those of the system of interest, this measurement becomes more coarse-grained, approximating the absence of the measurement in the ideal limit. The latter also entails that, from a partially ideal perspective, the observer can operationally access the system that is isomorphic to the effectively ideal one, given a fixed system of interest, because the measurement of the total charge allows the observer to post-select on the subset of total charges on which the operators are unitarily equivalent to the operator algebra of the system. This further emphasizes the advantage of optimal perspectives for a wide range of tasks that could also be achieved using any QRF for the same system of interest, such as the accessibility game in Ref.~\cite{delahamette2025accessibility}. While we proposed the extension of the accessibility game to non-ideal QRFs in the extra-particle approach, we leave a more detailed investigation for future work.

While our discussion of accessible information focused on convex spectra
for clarity, our main result holds for arbitrary spectra, as shown in
Apps.~\ref{app: Proof of Classification of QRF Perspectives} and
\ref{Proof for Theorem}, since the underlying theorems do not assume
convexity. Specifically, for any Abelian symmetry group, we proved that relational operators generate the algebra of $G$-invariant operators if and only if distinct total charges correspond to
distinct sets of compatible system charges (Theorem \ref{thm 2}). This requires non-ideality, since, for an ideal QRF, the function that outputs those sets of system charges is constant. For such non-ideal perspectives, relational operators are thus the building blocks of all $G$-invariant operators, and hence of the most general operators available to an observer without access to the laboratory frame, as argued in Refs.~\cite{Bartlett_2007, Castro_Ruiz_2021, Loveridge_2017, delaHamette_2021_perspectiveneutral, Garmier_2025}. This agrees with the result for the QRF with the trivial representation in Ref.~\cite{Garmier_2025}, in which relational operators already exhaust all $G$-invariant operators. In our classification, trivial QRFs have the most fully non-ideal perspective.

Moreover, we showed that products of relational operators in the partially ideal and fully non-ideal cases encode $G$-invariant information that is generally not relational, because they explicitly depend on the total charge. The information gain from these perspectives can then be interpreted as the consequence of the back-reaction of the system of interest onto the QRF, which is effectively caused by a general $G$-invariant measurement on the systems. This effective measurement arises from a relational instrument or a sequence of relational operations performed by the observer equipped with the QRF. We demonstrated the induced back-reaction through two examples, thereby explicitly describing the effect which was qualitatively introduced in \cite{Garmier_2025}. First, a momentum translation relative to a non-ideal QRF is generally not unitary and is naturally represented by a two-outcome quantum instrument, which succeeds only if the QRF has sufficient momentum to supply to the system. Its success probability amounts to a coarse-grained momentum measurement of the QRF, which is $G$-invariant but not relational. For states prepared by relationalization, the failure probability is strictly larger than zero, so a single recorded failure shows that the QRF is non-ideal. Second, we studied two successive measurements of time relative to a non-ideal quantum clock, which amount to a single measurement with non-relational POVM elements, revealing additional $G$-invariant information.

The interpretation of the information gain is generally grounded in algebraic arguments and further substantiated by physical examples. However, an algebraic expression is not automatically an experimental procedure. Whether sequences of relational operations can realize every effect in the algebra generated by relational operators remains open. Our examples show that some can be realized in this way. More generally, both the operational meaning of relational operators and how measurements relative to QRFs are physically implemented are still debated \cite{Loveridge_2017, Carette_2023, Castro-Ruiz_2025, Garmier_2025}. A complete analysis of the accessible information and back-reaction in the presence of finite resources requires answering these questions.

Throughout this work, we have focused on Abelian symmetry groups. Extending the classification and Theorem~\ref{thm 2} to non-Abelian groups requires the explicit derivation of the QRF jump in the extra-particle approach to non-ideal QRFs for non-Abelian groups. This is currently an open problem \cite{Garmier_2025}.

Finally, finite resources are unavoidable in gravitational settings, where a frame with unbounded energy or momentum would strongly curve spacetime. Our results suggest that such resource limitations need not be a drawback. Studying the information accessible relative to QRFs whose resources are bounded by gravity is an important direction for future work.

\vspace{0.5 cm}
\paragraph*{Acknowledgments.}
The authors would like to thank the QIT group at ETH Zurich for valuable discussions, and AG would also like to thank Esteban Castro-Ruiz, Elias Rothlin, Ladina Hausmann, and Guglielmo Gigante for insightful conversations. AG further thanks the QIT group at ETH Zurich and Renato Renner for their hospitality and their support and acknowledges support from the Onassis Foundation and the John S.~Latsis Public Benefit Foundation through their scholarship programmes.
SCG acknowledges support from the SNSF Ambizione Grant No.\ PZ00P2-208885, and from the SNSF grant No.\ 200021E\_232425.
ACdlH acknowledges support from the Institute for Theoretical Studies at ETH Zurich through a Junior Research Fellowship.
We thank the SwissMAP NCCR and the ETH Quantum Center for their support.
This work has been supported by the Klaus Tschira Foundation.
This research was funded in part by the Austrian Science Fund (FWF) [No.~10.55776/F71] and [No.~10.55776/COE1].
We acknowledge support from the \enquote{WithOut SpaceTime} (WOST) and \enquote{Open Quantum Systems and Causal Structure of Reality} projects, funded by the grants ID\# 63683 and ID\# 63795 respectively, from the John Templeton Foundation (JTF).
The opinions expressed in this work are those of the authors and do not necessarily reflect the views of the JTF.
This work is part of the European Union COST Action CA23130 \enquote{Bridging high and low energies in search of quantum gravity} (BridgeQG),
as well as the European Union COST Action CA23115 \enquote{Relativistic Quantum Information} (RQI).
For Open Access purposes, the author has applied a CC BY public copyright license to any author accepted manuscript version arising from this submission.
During the preparation of this work, the authors used the AI models Claude (Anthropic), ChatGPT (OpenAI), and Vibe (Mistral) to assist with literature search, text editing and proof checking. All output was verified and revised by the authors, who take full responsibility for the manuscript.

\nocite{apsrev42Control}
\bibliography{bibliography}
\bibliographystyle{apsrev4-2.bst}

\onecolumngrid
\appendix

\section{Details of Classification of QRF Perspectives}\label{app: Proof of Classification of QRF Perspectives}

In this appendix, we provide the details for Section \ref{sec: Classification of QRF Perspectives}, which are also relevant for Section \ref{sec: Accessible Information}. Our main tool is the construction of the perspective of a QRF for an Abelian symmetry group, as presented in Section \ref{sec: Perspective of a QRF for Abelian Groups}. 

\subsection{General Classification of QRF Perspectives}

First, we analyze the structure of the reduction function, since the perspective of a QRF for an Abelian $G$ is completely determined by the reduction function \cite{Garmier_2025}. The reduction function is given by the collection of reduced spectra $\kappa(r)$ for all total charges. The reduced spectrum $\kappa(r) = \sigma_S \cap (r - \sigma_A)$ is non-empty for every total charge $r=a+s\in\sigma_{AS}$, since it contains $s$,  and can be categorized into two types: full containment and partial overlap. The former corresponds to $\sigma_S \subseteq r-\sigma_A$ or $r-\sigma_A \subsetneq \sigma_S$, while the partial overlap refers to $\kappa(r)\subsetneq \sigma_S, r-\sigma_A$. 

A guiding principle for our analysis is the notion of resources of the reference frames. We interpret $\sigma_A$ as the \emph{available resources} of the reference frame that could resolve the degrees of freedom of $S$. For instance, the energy spectrum of a quantum clock can be interpreted as its available resources as a reference frame. Then, finite resources of the clock result in indistinguishable orientation POVM elements that may not allow to fully describe the system of interest. We quantify the resources of the reference frame via a \emph{length function} $\ell: \mathcal{P}(\Sigma) \to P$ that satisfies the axioms of monotonicity, translation invariance, and reflection invariance, and where $P$ is a partially ordered set. Generally, there exists a variety of length functions, such as the Haar measure induced by the dual group $\Sigma$, the diameter and the cardinality. In practice, it is convenient to choose the induced Haar measure as the length function, because it is always well-defined for the locally compact Abelian group $\Sigma$. We will later use the diameter as the length function for the classification when we restrict to convex QRF charge spectra.

Accordingly, using the three axioms of the length function, the case of full containment $\sigma_S \subseteq r-\sigma_A$, for some total charges implies that the QRF has \emph{more resources} than the system of interest, that is $\ell_S\leq \ell_A$, where $\ell_A:=\ell(\sigma_A)$ and $\ell_S:=\ell(\sigma_S)$. Then, $\kappa(r)=\sigma_S$ for those total charge values. As a result, there exists a subalgebra 
\begin{equation}\label{S:A|A R_2}
    \mathcal{A}_{S:A|A}^{R_I}=\left( \bigoplus_{r\in R_I} \hat{\mathrm{id}}_{r,X} \right) \otimes \mathcal{O}_{S}\subseteq \mathcal A_{S:A|A}
\end{equation}
where $R_I$ was introduced in Eq.~\eqref{R_I}. Owing to the importance of $R_I$, it is useful to write it as:
\begin{equation}
    R_I= \{r \in \sigma_{AS} :\; \sigma_S \subseteq r - \sigma_A\}=\bigcap_{s\in \sigma_S}(s+\sigma_A),
\end{equation}
where the second equality is proved by
    \begin{alignat*}{2}
        \sigma_S \subseteq r - \sigma_A &\iff \forall\,s\in\sigma_S, \exists\,a\in \sigma_A :&&\; s = r - a \\
        &\iff \forall\,s\in\sigma_S, \exists\,a\in\sigma_A :&&\; r = s + a \\
        &\iff \forall\,s\in\sigma_S :&&\; r \in s + \sigma_A \\
        &\iff r \in \bigcap_{s \in \sigma_S} (s + \sigma_A).&&
    \end{alignat*}
\noindent
Therefore, as Eq.~\eqref{S:A|A R_2} yields
\begin{equation}
     \mathcal{A}_{S:A|A}^{R_I} \cong \mathcal{O}_S,
\end{equation}
the structure of $S{:}A|A$ for $r\in R_I$ is the same as that of $S|L$. This intuitively means that the QRF can fully describe the degrees of freedom of $S|L$ in the $r$-sectors for $r\in R_I$, as expected from a QRF equipped with more resources than the system of interest. If $R_I\subsetneq\sigma_{AS}$ and $R_I\neq\varnothing$, the behavior of $A$ as a reference frame resembles that of an ideal QRF for $r\in R_I$ and its perspective is called \emph{partially ideal}. If $R_I=\sigma_{AS}$, the perspective of the QRF is called \emph{effectively ideal}. An equivalent definition of an effectively ideal perspective is given through the following proposition:
\begin{proposition}
    \begin{equation}
        R_I=\sigma_{AS} \quad \Longleftrightarrow \quad \sigma_A +(\sigma_S-\sigma_S)=\sigma_A.
    \end{equation}
\end{proposition}
\begin{proof}
    Let $\sigma_A, \sigma_S \subseteq \Sigma$.
    Then,
    \begin{alignat*}{2}
        R_I = \sigma_{AS} &\iff \forall\,r\in \sigma_{AS}:\; &&\sigma_S \subseteq r - \sigma_A \\
        &\iff \forall\,r\in\sigma_{AS}\,\forall\,s\in\sigma_S:\; &&r - s \in \sigma_A \\
        &\iff \forall\,a_0\in\sigma_A\,\forall\,s_0,s\in\sigma_S:\; &&a_0 + s_0 - s \in \sigma_A \\
        &\iff \forall\,a_0\in\sigma_A\,\forall\,t\in\sigma_S-\sigma_S:\; &&a_0 + t \in \sigma_A \\
        &\iff \sigma_A + (\sigma_S - \sigma_S) \subseteq \sigma_A.&&
    \end{alignat*}
    Since $0 \in \sigma_S - \sigma_S$, the reverse inclusion always holds:
    $\sigma_A + (\sigma_S - \sigma_S) \supseteq \sigma_A$.
\end{proof}
\noindent
Mathematically, this condition says that the spectrum of an effectively ideal QRF is invariant under translations by charges in $\sigma_S-\sigma_S$. This implies that $\sigma_A$ is a union of cosets of the subgroup generated by $\sigma_S-\sigma_S$ \cite{Gelca2017}. Interestingly, this shows that a non-ideal QRF may be effectively ideal, because there may exist charge spectra $\sigma_A\subsetneq \Sigma$ that satisfy this condition. For example, for the group of rotations around a fixed axis $G=\mathrm U(1)$ and a QRF with spectrum $\sigma_A=2 \mathbb Z$, the QRF is non-ideal, but effectively ideal for any system with only even or only odd angular momentum eigenvalues.

Conversely, the perspective of a QRF is called fully non-ideal if $R_I=\varnothing$. That is, there exists no total charge $r$ such that $\sigma_S\subseteq r-\sigma_A$, hence $\kappa(r)\subsetneq \sigma_S$ for all $r$. As a result, it holds that
\begin{equation}
    \mathcal{O}_{k,S}\subsetneq \mathcal{O}_{S} \quad \forall \; k\in \kappa(\sigma_{AS}) \quad \Longrightarrow \quad  \mathcal{A}_{S:A|A} \ncong \mathcal{O}_S.
\end{equation}
Note that full non-ideality corresponds to sectors with $\kappa(r)=r-\sigma_A\subsetneq \sigma_S$ or $\kappa(r)\subsetneq r-\sigma_A, \sigma_S$. The latter inclusion is also present in the partially ideal case for $r\in \sigma_{AS}\backslash R_I$. The most fully non-ideal perspective is the trivial one that corresponds to the trivial QRF. The trivial QRF introduced in Section \ref{sec: Perspective of a QRF for Abelian Groups} has $\sigma_A=\{a\}$  which results in a reduced spectrum with a single element for each total charge value. Then, $\mathcal{A}_{S:A|L}=\mathsf{R}_A[\mathcal O_S]\cong \mathsf{G}_S[\mathcal O_S]$, due to the absence of QRF resources, that is $\ell_A=\ell(\{a\})<\ell_S$. 

\subsection{Classification of QRF Perspectives by the Amount of Resources}

In general, the classification in terms of $\ell_A-\ell_S$ follows from the previous discussion, but is not necessarily equivalent, because the implication $\ell_S \leq \ell_A\Longrightarrow R_I\neq\varnothing$ depends on the choice of the length function and on the spectra. For example, if $G = \mathrm U(1)$, then $\Sigma=\mathbb Z$, and the cardinality and the diameter are both valid length functions. However, if $\sigma_A = \{0,3,7\}$ and $\sigma_S=\{0,1\}$, then $|\sigma_S|=2\leq 3=|\sigma_A|$ and $\mathrm{diam}(\sigma_S) =1\leq 7=\mathrm{diam}(\sigma_A)$, respectively, even though $R_I=\varnothing$. Note also that $\kappa(r)\subsetneq r-\sigma_A, \sigma_S$, because $\nexists \; r\in \sigma_{AS}: r-\sigma_A \subseteq \sigma_S$. Hence, QRF perspectives can be categorized by $\ell_A-\ell_S$ under additional assumptions. We will mainly assume that the charge spectrum of the QRF is convex. Convex charge spectra are very common in quantum theory, as they often arise from the algebra of creation and annihilation operators. Well-known examples of convex charge spectra appear in the theory of the quantum harmonic oscillator and angular momentum. To proceed, we restrict to $G$ with $\Sigma$ that admits a totally ordered subgroup $H$, because the latter permits a natural notion of convexity \cite{levi1942ordered, Kazmi_2023}. Such symmetry groups $G$ of physical importance are e.g.~the groups $\mathrm U(1)$ and $(\mathbb{R},+)$, with $\Sigma=\mathbb Z$ and $\mathbb R$, respectively.

Let now $H$ be a subgroup equipped with a translation-invariant total order $\leq$, namely, $x\leq y \Rightarrow x+h\leq y+h$ $(x,y,h\in H)$. Each coset $a_0+H$ inherits a total order: for $x,y\in a_0+H$, define $x\leq y \Leftrightarrow 0\leq  y-x\in H $. We call $\sigma_A \subseteq a_0+H$  \emph{convex} if $x,y\in\sigma_A$ and $x\le z\le y$ imply $z\in\sigma_A$.\footnote{Because the definition of convexity depends on the choice of $H$, we could also call it $H$-convexity.} For $a_1 \in (a_0 + H) \cup \{-\infty\}$ and $a_2 \in (a_0 + H) \cup \{\infty\}$, we define the closed interval
\begin{equation}
    [a_1,a_2]_H := \{ a\in a_0 + H \;|\; a_1 \leq a \leq a_2\},
\end{equation}
where we set $-\infty < a$ and $a < \infty$ for all $a \in a_0 + H$. Every such interval is convex, generalizing closed intervals of real numbers to more general Abelian groups. The definition of convexity extends to incorporate open and half-open intervals as long as they are defined on $H$. It is then easy to show that an analogous condition to that in Proposition \ref{Proposition for Classification} below holds, except for the optimal case, $d_A=d_S$. The optimal case requires more careful considerations similar to the semi-bounded case, as explained in the last paragraph of the subsection. In what follows, we restrict attention to closed intervals.

From now on, we also quantify the resources of $A$ ($S$) by the diameter of $\sigma_A$ ($\sigma_S$) which we denote by $d_A$ ($d_S$), i.e.~$d_A:=\sup\{\,y-x \;|\: x,y\in \sigma_A,\ x\le y\,\}\in H\cup \{\infty\}$. Thus, the classification of QRF perspectives can be equivalently expressed as follows:\footnote{In the paper, we are only interested in systems of interest with $\sigma_S$ containing more than one element, because if $\sigma_S$ is a singleton set, a QRF is not needed for the description of $S$ in the sense that $\mathcal{A}_{S:A|L}=\mathsf{R}_A[\mathcal{O}_S]\cong \mathcal{O}_S$ for any QRF, including the trivial one. Then, $\sigma_S\subseteq H$ implies that $H\neq \{0\}$, because $\sigma_S-\sigma_S\subseteq H$ and choosing $s\neq s'$ in $\sigma_S$ leads to $h = s-s'\neq 0$ in $H$.}
\begin{proposition}\label{Proposition for Classification}
    Let $\Sigma$ be an Abelian group and let $\leq$ be a translation-invariant total order on a subgroup $H\subseteq \Sigma$. Let $\sigma_A=[a_1,a_2]_H$  and $\sigma_S \subseteq s_0 +H$\footnote{If $\sigma_S$ is not in a single coset of $H$, then the perspective is fully non-ideal, because $\sigma_S\subseteq r-\sigma_A$ does not hold for any $r\in \sigma_{AS}$.} be such that $\inf \sigma_S$, $\sup \sigma_S$ exist and lie in $s_0+H$. Then, the perspective of $A$ is effectively or partially ideal if and only if $d_S \leq d_A$.
\end{proposition}
\begin{proof}
We use the conventions $-\infty<h<+\infty$ and $h\pm\infty=\pm\infty$ for all
$h\in \Sigma$. We want to show that
$$
 R_I \neq \varnothing\quad \iff \quad  d_S\le d_A.
$$
Let $r\in R_I$. For every 
$s\in\sigma_{S}$,
$$
r\in s+\sigma_A=[s+a_1,s+a_2]_H\subseteq a_0+s_0+H.
$$
Hence, $R_I\subseteq a_0+s_0+H$. Then, 
\begin{equation*}
    \begin{split}
        r\in R_I &\iff \forall\; s\in \sigma_S : s+a_1\leq r\leq s+a_2 \\
        &\iff \sup (\sigma_S+a_1)\leq r \leq \inf (\sigma_S + a_2)\\
        & \iff \sup \sigma_S+a_1\leq r \leq \inf \sigma_S + a_2\\
        & \iff  r \in [\sup \sigma_S+a_1, \inf
        \sigma_S + a_2]_H.
    \end{split}
\end{equation*}
Therefore,
$$
R_I=[\sup \sigma_S+a_1, \inf \sigma_S + a_2]_H.
$$
\noindent
\emph{Bounded case (both $a_1$ and $a_2$ finite):}
If $R_I$ is not empty, then also $\sup \sigma_S+a_1\leq\inf \sigma_S + a_2$ from the above equivalences and by transitivity of $\leq$. Conversely, if $\sup \sigma_S+a_1\leq\inf \sigma_S + a_2$, then $\sup \sigma_S+a_1\in R_I$ by reflexivity of $\leq$. Finally, $ (\inf \sigma_S + a_2)-(\sup \sigma_S+a_1)=d_A-d_S\in H$, thus $\inf \sigma_S + a_2\geq\sup \sigma_S+a_1\iff d_A\geq d_S$ in $H$.

\medskip
\noindent
\emph{Semi-bounded and unbounded case (at least one of $a_1$ or $a_2$ infinite):}
Then, $d_A=\infty>d_S$, since $d_S\in H$. Hence, $d_A \geq d_S$ always, and it remains to show that
$R_I\neq\varnothing$. If $a_1$ is finite and  $a_2=\infty$, $R_I=[\sup \sigma_S+a_1,\infty]_H$, which contains $\sup \sigma_S+a_1\in a_0+s_0+H$ by reflexivity of $\leq$. Similarly, if $a_2$ is finite, $R_I=[-\infty,\inf \sigma_S+a_2]_H$. If $a_1=-\infty$ and $a_2=\infty$, then $R_I=a_0+s_0+H$.
\end{proof}
\noindent
It is worthwhile to mention that the assumption of total order is stronger than necessary. The proof only uses translation invariance of the order and the existence of \(\inf \sigma_S\) and \(\sup \sigma_S\). Consequently, an analogous statement holds when \(H\) is partially ordered and these bounds exist. A prominent example is $\Sigma=\mathbb{R}^n$ (or $\mathbb Z^n$) with the coordinate-wise order. There $\sigma_A$ is the cartesian product of $n$ intervals, \(\inf \sigma_S\) and \(\sup \sigma_S\) are coordinate-wise infimum and supremum, and $d_S \leq d_A$ becomes an inequality for each interval. These generalizations are not studied further here.

In addition to Proposition \ref{Proposition for Classification}, we can distinguish the effectively ideal class from the partially ideal one using the following proposition:
\begin{proposition}\label{prop: effective ideality}
Let $\Sigma$ be an Abelian group and let $\leq$ be a translation-invariant total order on a subgroup $H\subseteq \Sigma$. Let $\sigma_S \subseteq s_0+H$ be a non-singleton set and $\sigma_A=[a_1,a_2]_H$. Then, 
\begin{equation}
    \sigma_A+(\sigma_{S}-\sigma_S) = \sigma_A \iff a_1=-\infty \text{ and } a_2=+\infty \iff \sigma_A = a_0+H \implies d_A=\infty.
\end{equation}
\end{proposition}
\begin{proof}
Since \(\sigma_S\subseteq s_0+H\), we have \(\sigma_S-\sigma_S\subseteq H\). Choose $s,s'\in \sigma_S$ such that $s\neq s'$ and set $h=s-s'\in H$. Then, $h\neq0$. Because of the total order, $h>0$ or $-h>0$. Since $\sigma_S-\sigma_S=-(\sigma_S-\sigma_S)$, $-h,h\in\sigma_S-\sigma_S$. Thus, we may choose $d\in\{h,-h\}\subseteq \sigma_S-\sigma_S$ with $d>0$ and $-d\in \sigma_S-\sigma_S$.

\noindent$(\Leftarrow)$ Suppose that \(\sigma_A=a_0+H\). Then,
\begin{equation*}
\sigma_A+(\sigma_S-\sigma_S)=(a_0+H)+(\sigma_S-\sigma_S)=a_0+H=\sigma_A,
\end{equation*}
where we used \(\sigma_S-\sigma_S\subseteq H\).

\noindent$(\Rightarrow)$ Suppose that $\sigma_A+(\sigma_S-\sigma_S)=\sigma_A$, and choose $d>0$ with $\pm d\in \sigma_S-\sigma_S$ as above. First, assume $\sigma_A$ is bounded above. Then, it has a greatest element $a_2$ and $a_2+d\in \sigma_A+(\sigma_S-\sigma_S)=\sigma_A$, so $a_2+d\le a_2 \iff d\leq 0$, contradicting $d>0$. Hence, $a_2=\infty$. Second, assume $\sigma_A$ is bounded below. Then, it has a least element $a_1$ and $a_1-d\in \sigma_A+(\sigma_S-\sigma_S)=\sigma_A$, so $a_1\le a_1-d \iff d\le 0$, contradicting $d>0$. Hence, $a_1=-\infty$. Finally, let $x\in a_0+H$. Because $\sigma_A$ is not bounded above, $x$ is not an upper bound and $\exists \; a'\in \sigma_A$ with $x<a'$. Similarly, $\exists \; a''\in \sigma_A$ with $a''<x$. By convexity, $x\in \sigma_A$. Therefore, $\sigma_A=a_0+H$.

Finally, we prove that the differences of points of a full coset
$a_0+H$ are unbounded in $H$. Since the argument works for every coset, it also applies to $H$. As $H\neq\{0\}$, choose $h\in H$ with $h\neq 0$. Without loss of generality, we assume $h>0$, as $H$ is totally ordered. Let $g\in H$ be any element. We show $g$ is not an upper bound of the differences.
Set
\[
  t=\max(g,0)+h ,
\]
where $\max(g,0)$ exists because the order is total. Since $h>0$, translation
invariance yields
\[
  t>\max(g,0)\ge g
  \qquad\text{and}\qquad
  t>\max(g,0)\ge 0 .
\]
Let $\sigma_A=a_0+H$ be any coset. Then,
\[
x=a_0 \in \sigma_A \quad \text{and} \quad y=a_0+t \in \sigma_A,
\]
due to $t\in H$. Because
\[
y-x=t\ge 0 \implies x\le y,
\]
$y-x=t$ is one of the
differences defining $d_A:=\sup\{\,y-x \;|\: x,y\in \sigma_A,\ x\le y\,\}$ and $t>g$. Thus, no element of $H$ bounds the differences from above, as $g$ was arbitrary. Therefore, $d_A=\infty$ for every $a_0\in \Sigma$.
\end{proof}
\noindent
This proposition also allows us to see that an effectively ideal QRF is ideal if $H=\Sigma$. For example, if $G = \mathbb{R}$, there exists no proper non-trivial subgroup of $\Sigma$ such that $\sigma_A = a_0 + H$ is a continuous interval \cite{Gelca2017}. Thus, $H = \Sigma=\mathbb R$ entails that effective ideality is equivalent to ideality for $G = \mathbb{R}$ and $d_A$ is infinite. However, $d_A = \infty $ does not necessarily imply that $A$ is effectively ideal. The case of semi-bounded momentum spectra for $G = \mathbb{R}$ is an example, where the QRF is not effectively ideal with infinite resources. Such QRFs are therefore non-ideal despite their infinite resources.

To sum up, the classification of QRF perspectives in terms of $d_A-d_S$ in Table \ref{table: Classification of QRF perspectives} is based on Propositions \ref{Proposition for Classification} and \ref{prop: effective ideality} under the assumptions stated there. However, Proposition \ref{Proposition for Classification} excludes the case of $d_S = \infty \iff \inf \sigma_S = - \infty$ or $\sup \sigma_S = \infty$. In combination with the boundedness of $\sigma_A$, there are five exceptions to the proposition. The case of unbounded $\sigma_A$ and $\sigma_S$ is covered by Proposition \ref{prop: effective ideality}. If $\sigma_A$ is bounded and $\sigma_S$ is semi-bounded or unbounded, $R_I=\varnothing$, as a result, the perspective of $A$ is fully non-ideal. This is consistent with $d_A<d_S=\infty$. If $\sigma_A$ is semi-bounded, and $\sigma_S$ is unbounded, the perspective is also fully non-ideal. However, if $\sigma_A$ and $\sigma_S$ are semi-bounded, the perspective can be either partially ideal or fully non-ideal and no criterion of $d_A-d_S$ holds. The correct condition is that every direction in which $\sigma_S$ is unbounded must be \enquote{matched} by an unbounded $\sigma_A$ in the opposite direction. We have thus covered all possible cases, extending Table \ref{table: Classification of QRF perspectives} to the case of $d_S=\infty$.

\subsection{Explicit Derivation of QRF Perspectives}

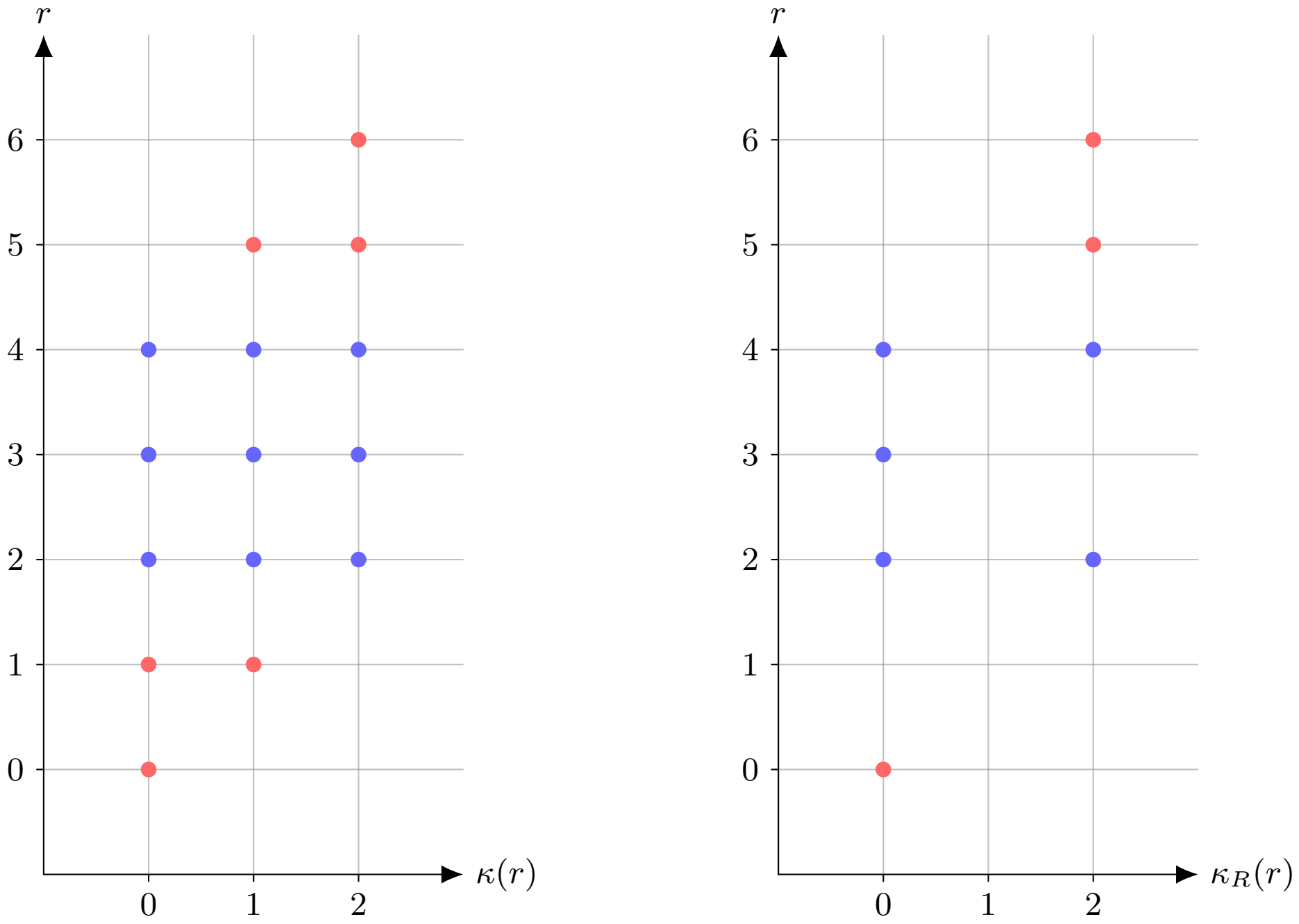
\begin{figure}[!ht]
    \centering

    \begin{tikzpicture}[dot/.style={fill,circle,inner sep=1.5pt}]
        \begin{scope}
            \foreach \x in {0,1,2}{
                \draw[gray,opacity=0.5] (\x,-1) -- (\x,7);
            };
            \foreach \y in {0,1,...,6}{
                \draw[gray,opacity=0.5] (-1,\y) -- (3,\y);
            };
        
            \draw[<->] (-1,7) node[above] {$r$} -- (-1,-1) -- (3,-1) node[right] {$\kappa(r)$};

            \node[blue!60!white,dot] at (0,2) {};
            \node[blue!60!white,dot] at (0,3) {};
            \node[blue!60!white,dot] at (0,4) {};
            \node[blue!60!white,dot] at (1,2) {};
            \node[blue!60!white,dot] at (1,3) {};
            \node[blue!60!white,dot] at (1,4) {};
            \node[blue!60!white,dot] at (2,2) {};
            \node[blue!60!white,dot] at (2,3) {};
            \node[blue!60!white,dot] at (2,4) {};

            \node[red!60!white,dot] at (0,1) {};
            \node[red!60!white,dot] at (0,0) {};
            \node[red!60!white,dot] at (1,1) {};

            \node[red!60!white,dot] at (1,5) {};
            \node[red!60!white,dot] at (2,5) {};
            \node[red!60!white,dot] at (2,6) {};
        
            \foreach \x in {0,1,2}{
                \draw[] (\x,-1) -- ++(0,-2pt) node[below] {$\x$};
            };
            \foreach \y in {0,1,...,6}{
                \draw[] (-1,\y) -- ++(-2pt,0) node[left] {$\y$};
            };
        \end{scope}

        \begin{scope}[shift={(7,0)}]
            \foreach \x in {0,1,2}{
                \draw[gray,opacity=0.5] (\x,-1) -- (\x,7);
            };
            \foreach \y in {0,1,...,6}{
                \draw[gray,opacity=0.5] (-1,\y) -- (3,\y);
            };
        
            \draw[<->] (-1,7) node[above] {$r$} -- (-1,-1) -- (3,-1) node[right] {$\kappa_R(r)$};

            \node[blue!60!white,dot] at (0,2) {};
            \node[blue!60!white,dot] at (0,3) {};
            \node[blue!60!white,dot] at (0,4) {};
            \node[blue!60!white,dot] at (2,2) {};
            \node[blue!60!white,dot] at (2,4) {};

            \node[red!60!white,dot] at (0,0) {};

            \node[red!60!white,dot] at (2,5) {};
            \node[red!60!white,dot] at (2,6) {};
        
            \foreach \x in {0,1,2}{
                \draw[] (\x,-1) -- ++(0,-2pt) node[below] {$\x$};
            };
            \foreach \y in {0,1,...,6}{
                \draw[] (-1,\y) -- ++(-2pt,0) node[left] {$\y$};
            };
        \end{scope}
    \end{tikzpicture}

    \caption{Let $R$ be a QRF for $G = \mathrm U(1)$ with $\sigma_R = \{0,2,3,4\}$ and
$Q$ be the system of interest with $\sigma_Q = \{0,2\}$. Both spectra are
non-convex with respect to $\mathbb Z$. Then, there exist a QRF $A$ and a
system $S$ with convex spectra $\sigma_A = [0,4]_{\mathbb Z} = \{0,1,2,3,4\}$
and $\sigma_S = [0,2]_{\mathbb Z} = \{0,1,2\}$ such that their perspective
\enquote{bounds} the perspective of $R$. \textbf{Left:} The reduced spectrum
$\kappa(r)$ of the perspective of $A$ as a function of the total charge $r$.  \textbf{Right:} The reduced spectrum
$\kappa_R(r)$ as a function of the total charge $r$. The perspective of $R$
is partially ideal, due to the $r$-sectors with $r=2,4$, and its graph is missing a number of points compared to that of
$A$, because of the non-convexity of $\sigma_R$ and $\sigma_Q$.}\label{FIG.3}
\end{figure}

We can bound the structure of QRF perspectives by deriving the reduction function for QRFs with convex charge spectra. More specifically, a QRF $A$ with a convex spectrum gives a bound on the reduction function for any QRF $R$, given a system of interest $Q$, with possibly non-convex $\sigma_R, \sigma_Q \subseteq H$, because we can choose $\sigma_A=\text{conv}(\sigma_R)=[a_1,a_2]_H$:
\begin{equation}\label{upper bound on any kappa}
    \kappa_R(r):=\sigma_Q\cap (r-\sigma_R)\subseteq\text{conv}(\kappa_R(r))\subseteq \text{conv}(\sigma_Q)\cap\text{conv}(r-\sigma_R)=\text{conv}(\sigma_Q)\cap(r-\sigma_A),
\end{equation}
where the convex hull of a set $\sigma_Q$ is the smallest set containing $\sigma_Q$ such that $x,y\in \text{conv}(\sigma_Q)$ and $x\leq z\leq y$ imply $z\in \text{conv}(\sigma_Q)$. If we additionally assume that $\text{conv}(\sigma_Q)=\sigma_S=[s_1,s_2]_H$, we can specify the bound on the reduced spectrum of the perspective of $R$ via the perspective of $A$:
\begin{equation}\label{eq: maximal structure}
    \kappa_R(r) \subseteq \sigma_S\cap(r-\sigma_A)\quad \forall \; r\in \sigma_{RQ}\subseteq \text{conv}\left(\sigma_{RQ}\right)=\text{conv}(\sigma_R)+\text{conv}(\sigma_Q) =\sigma_{AS}.
\end{equation}
From now on, we study the perspective of $A$ as the \enquote{maximal} structure of the perspective of $R$ in the sense of Eq.~\eqref{eq: maximal structure}. This is clearly illustrated in Fig.~\ref{FIG.3}. For non-convex spectra, the reduction function is also illustrated in the interactive diagrams of Ref.~\cite{Garmier_charge_diagrams}. To emphasize the physical aspects of finite resources, we assume $d_A,d_S<\infty$, while highlighting any important differences arising in the remaining cases, e.g.~we incorporate the ideal case by setting $a_1 \to -\infty$ and $a_2\to \infty$. The reduced spectrum of the perspective of $A$ is then written as
\begin{equation}\label{reduced spectrum}
        \kappa(r)=\sigma_S\cap(r-\sigma_A)
        = [s_1,s_2]_{H}\cap[r-a_2,r-a_1]_{H}=[\max(r-a_2,s_1),\min(r-a_1,s_2)]_{H}.
\end{equation}
Considering all admissible cases of $\max$ and $\min$, the intersection results in a piecewise function with respect to the total charge. 
\medskip
If $d_A > d_S$, the reduction function becomes
\begin{equation}\label{setofsets|B}
    \kappa(r) = 
\begin{cases}
[r-a_2,s_2]_{H}, & r \in R_3:= (s_1+a_2, s_2+a_2]_{H}, \\
[s_1, s_2]_{H},& r\in R_2:=[s_2+a_1,s_1+a_2]_{H},\\
[s_1,r-a_1]_{H},& r\in  R_1:=[s_1+a_1, s_2+a_1)_{H}.
\end{cases}
\end{equation}
Because the reduction function describes the structure of the perspective of a QRF, its graph offers a visual representation of a perspective, as depicted in Fig.~\ref{FIG.1}. Then, the graph of $\kappa$ is naturally divided into three regions:
\begin{itemize}
    \item [(i)] a lower right isosceles triangle: $\{(r,p)\in \{r\}\times \kappa(r)\;| \; r\in R_1\}$,
    \item [(ii)] a central rectangle: $\{(r,p)\in \{r\}\times \kappa(r)\;| \; r\in R_2\}$,
    \item [(iii)] an upper right isosceles triangle: $\{(r,p)\in \{r\}\times \kappa(r)\;| \; r\in R_3\}$.
\end{itemize}
Namely, the central region corresponds to a single $\kappa$-sector with $\kappa(r)=\sigma_S $ for all $r\in R_2$. In contrast, the triangles consist of many $\kappa$-sectors with height $\ell(R_1)=\ell(R_3)=d_S$, which refers to the subsystem with fewer resources. The triangular structure of the regions mathematically arises from the (semi-)boundedness of the spectra and the linearity of the conservation law of the total charge. As the total charge highly decreases or increases, $r-\sigma_A$ moves farther away from $\sigma_S$, as a result, $\kappa(r)$ reduces to a single point at the finite endpoints of the total charge spectrum. Namely, this phenomenon originates from the boundedness of the \emph{total resources} of the systems. Overall, the structure of the reduction function indicates that, in the presence of finite total resources, ideality is a property of the reference frame relative to the system of interest: the larger $d_A$ and the smaller $d_S$, the larger $R_2$ and the smaller $R_1\cup R_3$ and the more the QRF resembles an ideal QRF. In addition, the more resources the QRF has than the system of interest, the smaller the triangles are compared to the central rectangle. In the ideal limit, the triangles disappear and the central rectangle extends to infinity. Note, also, that, the case of semi-bounded $\sigma_A$ is a direct application of the results of the ideal and the partially ideal case.

The previous paragraph summarizes the main properties of a partially ideal perspective based on the reduction function. This directly translates in terms of the algebra generated by relational operators. More specifically, the generated algebra \eqref{S:A|A} from the perspective of $A$ consists of three contributions:
\begin{equation}\label{eq: partially ideal algebra}
 \mathcal{A}_{S:A|A}
    = \mathcal{A}_{S:A|A}^{R_1}\oplus\mathcal{A}_{S:A|A}^{R_2}\oplus\mathcal{A}_{S:A|A}^{R_3},
\end{equation}
where
\begin{equation}
    \mathcal{A}_{S:A|A}^{R_1}= \bigoplus_{r\in R_1}  \hat{\mathrm{id}}_{r,X} \otimes \mathcal{O}_{\kappa(r),S},
\end{equation}
\begin{equation}
    \mathcal{A}_{S:A|A}^{R_2}= \left( \bigoplus_{r\in R_2}  \hat{\mathrm{id}}_{r,X} \right) \otimes \mathcal{O}_{S},
\end{equation}
\begin{equation}
    \mathcal{A}_{S:A|A}^{R_3}= \bigoplus_{r \in R_3}  \hat{\mathrm{id}}_{r,X} \otimes \mathcal{O}_{\kappa(r),S}.
\end{equation}
The non-trivial $r$-dependence of $\mathcal{O}_{\kappa(r),S}$ in the triangles signals the discrepancy between relational operators and the algebra generated by them, since the former do not explicitly depend on the total charge. In addition, the partial ideality due to $d_A\geq d_S$ implies that
\begin{equation}\label{ideality for r in R2}
    \mathcal{A}_{S:A|A}^{R_2}\cong \mathcal{O}_S .
\end{equation}
Then, Theorem \ref{Theorems projected onto sigma} (part 3) with $\sigma=R_1\cup R_3$, on which $\kappa$ is injective, shows that operators of $S{:}A|A$ restricted to $R_1\cup R_3$ are all $G$-invariant operators on these sectors.

\medskip
Moving on, if $d_A < d_S$, the algebra generated by relational operators consists of three contributions
\begin{equation}
    \mathcal{A}_{S:A|A}
    = \mathcal{A}_{S:A|A}^{R_1}\oplus\mathcal{A}_{S:A|A}^{R_2}\oplus\mathcal{A}_{S:A|A}^{R_3},
\end{equation}
where
\begin{equation}
    \mathcal{A}_{S:A|A}^{R_i}= \bigoplus_{r\in R_i}  \hat{\mathrm{id}}_{r,X} \otimes \mathcal{O}_{\kappa(r),S}
\end{equation}
and\footnote{Note that the sets $R_i$ are the same as before up to the relabeling $s_1\leftrightarrow a_1$ and $s_2\leftrightarrow a_2$, because of $d_A< d_S$.}
\begin{equation}\label{setofsets|A}
    \kappa(r)=
\begin{cases}
[r-a_2,s_2]_{H}, & r \in R_3:= (s_2+a_1,s_2+a_2]_{H} \\
[r-a_2, r-a_1]_{H},& r\in R_2:=[s_1+a_2,s_2+a_1]_{H},\\
[s_1,r-a_1]_{H},& r\in R_1:= [s_1+a_1, s_1+a_2)_{H}.
\end{cases}
\end{equation}
As a result, the central rectangle now becomes an oblique parallelogram mapped to multiple $\kappa$-sectors with $\kappa(r)= r- \sigma_A$. In particular, the graph of the reduction function can be partitioned into three regions: (i) a lower right isosceles triangle, (ii) a central oblique parallelogram, and (iii) an upper right isosceles triangle. As expected, the triangles in the partially ideal case similarly appear from the fully non-ideal perspective of $A$ with $d_A < d_S$, as they are formed in the presence of bounded resources. However, the height of the triangles is now given by $d_A$, because it has fewer resources than the system of interest. Moreover, the function \eqref{setofsets|A} shows that
\begin{equation}
    \kappa(r)\subsetneq \sigma_S \quad \forall\; r\in \sigma_{AS}\quad  \implies \quad S{:}A|A\ncong S|L .
\end{equation}

If $d_A = d_S$, the perspective of $A$ is partially ideal, but the set of total charges in the central parallelogram becomes $R_2=\{r_0:=s_1+a_2=s_2+a_1\}$ with $\kappa(r_0)=\sigma_S$. Hence, there exists exactly one $r$-sector, such that $\mathcal{A}_{S:A|A}^{R_2}\cong \mathcal{O}_S$. This renders the perspective with $d_A=d_S$ the least partially ideal one.

\medskip
Finally, the explicit form of the reduction function \eqref{reduced spectrum} also shows when $\kappa$ is injective, as used in
Section \ref{sec: Accessible Information}:
\begin{proposition}
    Let $\Sigma$ be an Abelian group and let $\leq$ be a translation-invariant total order on a subgroup $H\subseteq \Sigma$. Let $\sigma_A=[a_1,a_2]_H$ and $\sigma_S=[s_1,s_2]_H$ with $d_A,d_S<\infty$. Then, $\kappa$ is injective if and only if $d_A\leq d_S$.
\end{proposition}
\begin{proof}
Let $\leq$ be a total order on $H$. Both endpoints of $\kappa(r)$, $\max(r-a_2,s_1)$ and $\min(r-a_1,s_2)$, are non-decreasing in $r$. Suppose $\kappa(r)=\kappa(r')$ for $r<r'$. Equality of the lower endpoints requires $r'-a_2\leq s_1$, and equality of the upper endpoints requires $r-a_1\geq s_2$. Hence $s_2+a_1\leq r<r'\leq s_1+a_2$, which implies $d_S<d_A$. Conversely, if $d_A>d_S$, the distinct total charges $s_2+a_1$ and $s_1+a_2$ both have $\kappa=\sigma_S$. Therefore, $\kappa$ is injective if and only if $d_A\leq d_S$.
\end{proof}
\noindent
The injectivity of $\kappa$ is clearly illustrated by the graph of the reduction function of a fully non-ideal perspective, such as in Fig.~\ref{FIG.1}.

\section{Proof of Theorems \ref{thm 1} and \ref{thm 2}}\label{Proof for Theorem}

We use the structure of the QRF perspective for Abelian $G$ derived in Section \ref{sec: Perspective of a QRF for Abelian Groups}. Because the algebra of $G$-invariant operators, by definition, contains all operators that commute with the global action of $G$, it takes the form
\begin{equation}
   \mathsf{V}^{\to A}\circ\mathsf{G}_{AS}[\mathcal{O}_{AS}]= \bigoplus_{k\in\kappa( \sigma_{AS})}  \bigoplus_{r\in \kappa^{-1}(k)} \mathcal{O}_{r,X}\otimes \mathcal{O}_{k,S}.
\end{equation}
It will be useful to consider a slightly more general setting than that in Theorems \ref{thm 1} and \ref{thm 2}: the algebra of $G$-invariant operators projected onto $\sigma\subseteq \sigma_{AS}$ is
\begin{equation}\label{proof:eq1}
   \mathsf{V}^{\to A}\circ\mathsf{G}_{AS}[\mathcal{O}_{AS}]^{\sigma}= \bigoplus_{k\in\kappa( \sigma)}  \bigoplus_{r\in \sigma\cap\kappa^{-1}(k)} \mathcal{O}_{r,X}\otimes \mathcal{O}_{k,S}.
\end{equation}
Likewise, the algebra generated by relational operators \eqref{S:A|A} restricted to $\sigma$ is given by
\begin{equation}\label{proof:eq2}
    \mathcal{A}_{S:A|A}^{\sigma} =\bigoplus_{k\in\kappa( \sigma)} \left( \bigoplus_{r\in \sigma\cap\kappa^{-1}(k)} \hat{\mathrm{id}}_{r,X} \right) \otimes \mathcal{O}_{k,S}
\end{equation}
and the restricted space of relational operators can be written as
\begin{equation}
    \mathsf{V}^{\to A}\circ\mathsf{R}_{A}[\mathcal{O}_S]^{\sigma} =\bigoplus_{k\in\kappa( \sigma)} \left( \bigoplus_{r\in \sigma\cap\kappa^{-1}(k)} \hat{\mathrm{id}}_{r,X} \right) \otimes \hat \pi_{k,S}\mathcal{O}_{S} \hat \pi_{k,S}.
\end{equation}
However, the operators in the restricted spaces $\mathcal{A}_{S:A|A}^{\sigma}$ or $\mathsf{V}^{\to A}\circ\mathsf{R}_{A}[\mathcal{O}_S]^{\sigma}$ may not be contained in the original spaces, because the projectors onto $\sigma$ may not be in the original spaces, thereby mapping the operators outside of them. For the subalgebra $\mathsf{V}^{\to A}\circ\mathsf{G}_{AS}[\mathcal{O}_{AS}]^{\sigma}$ this does not happen, as the projector is a $G$-invariant operator and its multiplication with $G$-invariant operators yields a $G$-invariant operator. Therefore, the physical meaning of operators in $\mathcal{A}_{S:A|A}$ and $\mathsf{V}^{\to A}\circ\mathsf{R}_{A}[\mathcal{O}_S]$ descends straightforwardly onto $\mathcal{A}_{S:A|A}^{\sigma}$ and $\mathsf{V}^{\to A}\circ\mathsf{R}_{A}[\mathcal{O}_S]^{\sigma}$, respectively, only when the latter spaces are subspaces of the former. An example of this is Eq.~\eqref{A:B|B_R1}, where $\mathcal{A}_{S:A|A}^{\sigma}$ is closed under multiplication and the projectors onto $\sigma$ are contained in them. Otherwise, the physical interpretation of the restricted spaces is less clear. Despite this, they will however be useful for us from a mathematical standpoint.

As a prerequisite for the proofs of Theorems \ref{thm 1} and \ref{thm 2}, it is useful to prove the equivalent decompositions of operators in the algebra generated by relational operators: any operator $\hat{A}_{S:A|A} \in \mathcal{A}_{S:A|A} $, according to Eq.~\eqref{arbitrary op in S:A|A} decomposes as
    \begin{equation}\label{eq: equiv decomposition}
        \hat{A}_{S:A|A} =\sum_{r\in \sigma_{AS}} \sum_{p,p'\in \kappa(r)} a_{p,p'}^{\kappa(r)}\ket{r}\bra{r}_{X} \otimes \ket{p}\bra{p'}_S=\sum_{p,p'\in \sigma_S} \sum_{r\in R(p,p')} a_{p,p'}^{\kappa(r)}\ket{r}\bra{r}_{X} \otimes \ket{p}\bra{p'}_S,
    \end{equation}
where $a^{\kappa(r)}_{p,p'}=\bra{p}\hat{A}_{\kappa(r),S}\ket{p'}$ with $\hat{A}_{\kappa(r),S}\in \mathcal{O}_{\kappa(r),S}$ and $R(p,p'):=\{r: p,p'\in \kappa(r)\}$. We have dropped any degeneracy labels in the orthonormal bases, because the relevant sets depend only on the charges. The second equality in Eq.~\eqref{eq: equiv decomposition} follows from interchanging the summation indices in the operator given the set: 
\begin{equation}\label{eq: set T}
    T:=\{(p,p',r): r\in \sigma_{AS}, p,p'\in \kappa(r)\}=\{(p,p',r): p,p'\in \sigma_S, r\in R(p,p')\}.
\end{equation}
The sums in both decompositions in Eq.~\eqref{eq: equiv decomposition} add exactly the same terms, with each term counted once, only in a different order. Note, also, that $R(p,p')=R(p)\cap R(p')$, where for all $p\in \sigma_S$,
\begin{equation}
    R(p):=\{r:p\in \kappa(r) \}=\{r:p\in r-\sigma_A\}=\{r\in p+ \sigma_A \}=p+\sigma_A.
\end{equation}
Since relational operators are not labeled by $\kappa(r)$, the coefficients of a relational operator for every $p,p' \in \sigma_S$ are supported on $R(p,p')$. Because the operators $\ket{r}\bra{r}_X \otimes \ket{p}\bra{p'}_S $ are linearly independent, the decomposition \eqref{eq: equiv decomposition} shows that
\begin{equation}\label{eq: used equiv in proofs}
    \hat{A}_{S:A|A} \in \mathcal{A}_{S:A|A} 
    \text{ and }  \hat{A}_{S:A|A}\in \mathsf{V}^{\to A}\circ\mathsf{R}_A[\mathcal{O}_{S}] \iff   a^{\kappa(r)}_{p,p'} \text{ constant over all } r \in R(p,p'), \forall \; p,p'\in \sigma_{S}\;
\end{equation}
The same holds analogously if we restrict the operators to any non-empty subset $\sigma\subseteq \sigma_{AS}$. As a result, for each pair $(p,p')$, $R(p,p')$ quantifies the spread of relational operators over multiple total-charge sectors. This can be intuitively interpreted as how well the relationalization of $S|L$ encodes the information about $S|L$ on the total-charge sectors given the resources of the QRF. For example, the relationalization with respect to a trivial QRF results in sets $R(p,p')$ that contain a single total charge value when $p = p'$ and are empty when
$p \neq p'$. 

Theorems \ref{thm 1} and \ref{thm 2} are a consequence of the following more general theorem:
\begin{theorem}\label{Theorems projected onto sigma}
  
  Let $\sigma\subseteq\sigma_{AS}$ be
  non-empty. Then:
  \begin{enumerate}
  \item $\forall \; r,r'\in \sigma: \; \kappa(r)=\kappa(r') \text{ or } \kappa(r)\cap \kappa(r') = \varnothing$
  if and only if
  \begin{equation}
    \mathcal{A}_{S:A|L}^{\sigma}
    = \mathsf{R}_{A}[\mathcal{O}_{S}]^{\sigma}.
  \end{equation}
  \item $\kappa(r)=\sigma_S$ for all $r\in\sigma$
  if and only if
  \begin{equation}
    \mathcal{A}_{S:A|A}^{\sigma}
     = \left(\bigoplus_{r\in \sigma}\hat{\mathrm{id}}_{r,X}\right) \otimes \mathcal{O}_S\cong \mathcal{O}_S. 
  \end{equation}
  \item $\kappa$ is injective on $\sigma$
  if and only if
  \begin{equation}
    \mathcal{A}_{S:A|L}^{\sigma}
    = \mathsf{G}_{AS}[\mathcal{O}_{AS}]^{\sigma}.
  \end{equation}
  \end{enumerate}
  Here, the superscript $\sigma$ indicates the restriction onto the total charges in $\sigma$.
\end{theorem}

\begin{proof}
We will prove each statement one by one.

\medskip
\noindent 
\textit{1.} We show that the equality holds if and only if
\begin{equation}\label{eq: equiv condition 1}
    \forall \; r,r'\in \sigma: \quad \kappa(r)=\kappa(r') \text{ or } \kappa(r)\cap \kappa(r') = \varnothing.
\end{equation}
Sufficiency: Take an operator $\hat{A}\in\mathcal{A}_{S:A|A}^{\sigma}$ and let $p,p' \in \sigma_S$ be arbitrary. Furthermore, let $r,r'\in R(p,p')\cap \sigma$. Then, $p\in \kappa(r)\cap \kappa(r')$. Thus, Eq.~\eqref{eq: equiv condition 1} implies $\kappa(r)=\kappa(r')$. Hence, the coefficients of $\hat A$ are $a^{\kappa(r)}_{p,p'}=a^{\kappa(r')}_{p,p'}$. Since $r$ and $r'$ are general, $\hat{A}\in\mathsf{V}^{\to A}\circ\mathsf{R}_A[\mathcal{O}_S]^{\sigma}$ by Eq.~\eqref{eq: used equiv in proofs}.

\noindent
Necessity: Suppose Eq.~\eqref{eq: equiv condition 1} fails: there are $r,r'\in \sigma$ and $p\in \kappa(r)\cap \kappa(r')$, but $\kappa(r)\neq \kappa(r')$. Then, $r,r' \in R(p,p)\cap \sigma$. Since $\kappa(r)\neq \kappa(r')$, the coefficients $a^{\kappa(r)}_{p,p}$ and $a^{\kappa(r')}_{p,p}$ of a general operator $\hat{A}\in\mathcal{A}_{S:A|A}^{\sigma}$ are independent. We can thus consider an operator $\hat A \in \mathcal{A}_{S:A|A}^{\sigma}$ with $a^{\kappa(r)}_{p,p}=1$ and all other coefficients vanish. As a result, the coefficient for $p,p\in \sigma_S$ is not constant on $r,r'\in \sigma$. Therefore $\hat{A}\notin\mathsf{V}^{\to A}\circ\mathsf{R}_A[\mathcal{O}_S]^{\sigma}$ by Eq.~\eqref{eq: used equiv in proofs}.

\medskip
\noindent 
\textit{2.} $\kappa(r)=\sigma_S$ for $r\in \sigma$ implies that for all $p\in \sigma_S$
$$
    R(p)\cap \sigma=\{r\in \sigma: r\in p+ \sigma_A\}
    = \{r\in\sigma: r-p\in \sigma_A\}
    = \{r\in\sigma: p\in \kappa(r)\} =\sigma.
$$
Thus, 
$$ \forall \; p,p'\in \sigma_S : R(p,p')\cap \sigma = R(p)\cap \sigma=R(p')\cap \sigma=\sigma.$$ 
This means that $\forall\, r,r' \in \sigma : \kappa(r) \cap \kappa(r')=\sigma_S$,
and according to the first part of the theorem, this implies 
\begin{equation}
    \mathcal{A}_{S:A|L}^{\sigma}
    = \mathsf{R}_{A}[\mathcal{O}_{S}]^{\sigma}.
\end{equation}
From Eq.~\eqref{proof:eq2},
\begin{equation}
    \mathcal{A}_{S:A|A}^{\sigma}=\left( \bigoplus_{r\in \sigma\cap\kappa^{-1}(\sigma_S)} \hat{\mathrm{id}}_{r,X} \right) \otimes \mathcal{O}_{S}= \left( \bigoplus_{r\in \sigma} \hat{\mathrm{id}}_{r,X} \right) \otimes \mathcal{O}_{S}
\end{equation}
where we used that $\kappa(\sigma)=\{\sigma_S\}$. The converse directly follows by contradiction, assuming $\kappa(r) \neq \sigma_S$ for some $r\in \sigma$ in Eq.~\eqref{proof:eq2}.

\medskip
\noindent 
\textit{3.} 
If $\kappa$ is injective on $\sigma\subseteq \sigma_{AS}$, $\sigma\cap\kappa^{-1}(k) $ contains a single $r$, since for every $k\in \kappa(\sigma)$ there exists exactly one $r\in\sigma$ such that $\kappa(r)=k$. As a result, for a fixed $k\in \kappa(\sigma)$,
\begin{equation}
    \bigoplus_{r\in \sigma\cap\kappa^{-1}(k)} \mathcal{O}_{r,X}\otimes \mathcal{O}_{k,S}=\mathcal{O}_{r,X}\otimes \mathcal{O}_{k,S}.
\end{equation}
Because the subalgebras $\mathcal{O}_{r,X}$ are one-dimensional, 
\begin{equation}
    \mathcal{O}_{r,X}\otimes \mathcal{O}_{k,S} = \hat{\mathrm{id}}_{r,X} \otimes \mathcal{O}_{k,S}.
\end{equation}
Thus, Eq.~\eqref{proof:eq1} becomes
\begin{equation}
    \mathsf{V}^{\to A}\circ\mathsf{G}_{AS}[\mathcal{O}_{AS}]^{\sigma}=\bigoplus_{k\in\kappa( \sigma)} \hat{\mathrm{id}}_{\sigma\cap\kappa^{-1}(k),X} \otimes \mathcal{O}_{k,S}=\mathcal{A}_{S:A|A}^{\sigma} \quad \Longleftrightarrow \quad \mathcal{A}^{\sigma}_{S:A|L}=\mathsf{G}_{AS}[\mathcal{O}_{AS}]^{\sigma}
\end{equation}
where $\sigma\cap\kappa^{-1}(k)$ contains a single element for a given $k$.

Conversely, assume 
\begin{equation}
    \mathcal{A}^{\sigma}_{S:A|L}=\mathsf{G}_{AS}[\mathcal{O}_{AS}]^{\sigma},
\end{equation}
and suppose, for contradiction, $\kappa$ is not injective on $\sigma$. Then, there exist at least two distinct $r_1,r_2\in \sigma$ such that $\kappa(r_1)=\kappa(r_2)=k\in \kappa(\sigma)$. Then, on the left-hand side of the equality,
\begin{equation}
     \left( \hat{\mathrm{id}}_{r_1,X} \oplus\hat{\mathrm{id}}_{r_2,X}\oplus...\right) \otimes \mathcal{O}_{k,S}\subseteq \mathcal{A}_{S:A|A}^{\sigma},
\end{equation}
and on the right-hand side,
\begin{equation}
     (\mathcal{O}_{r_1,X}  \otimes \mathcal{O}_{k,S})\oplus(\mathcal{O}_{r_2,X} \otimes \mathcal{O}_{k,S})\oplus... \subseteq  \mathsf{V}^{\to A}\circ\mathsf{G}_{AS}[\mathcal{O}_{AS}]^{\sigma}.
\end{equation}
Thus, every operator in $\mathcal{A}_{S:A|A}^{\sigma}$ acts with the same operator of $\mathcal{O}_{k,S}$ on the sectors $r_1$ and $r_2$. Hence, $ \hat{\mathrm{id}}_{r_1,X} \otimes \mathcal{O}_{k,S}\subseteq\mathsf{V}^{\to A}\circ \mathsf{G}_{AS}[\mathcal{O}_{AS}]^{\sigma}$, but $\hat{\mathrm{id}}_{r_1,X} \otimes \mathcal{O}_{k,S}\not\subseteq \mathcal{A}_{S:A|A}^{\sigma}$, contradicting the assumed equality. Therefore, $\kappa$ must be injective on $\sigma$.
\end{proof}

The first part of the theorem for $\sigma=\sigma_{AS}$ provides the necessary and sufficient condition for the vector space of relational operators to be an operator algebra. The condition can be understood by the equivalent condition:
\begin{lemma}
    \begin{equation}
         \forall \; r,r'\in \sigma:\kappa(r)=\kappa(r') \text{ or } \kappa(r)\cap \kappa(r') = \varnothing \iff \forall \; p,p'\in \sigma_S:\;  R(p)\cap\sigma=R(p')\cap \sigma\text{ or }  R(p,p')\cap \sigma= \varnothing .
    \end{equation}
\end{lemma}
\begin{proof}
We prove that Eq.~\eqref{eq: equiv condition 1} is equivalent to
\begin{equation}\label{eq: equiv condition 2}
    \forall \; p,p'\in \sigma_S,\; R(p,p')\cap \sigma = R(p)\cap\sigma=R(p')\cap \sigma\text{ or }  R(p,p')\cap \sigma= \varnothing .
\end{equation}
\eqref{eq: equiv condition 1}$ \implies $ \eqref{eq: equiv condition 2}: Assume there is $r\in R(p,p')\cap \sigma$, and take any $r'\in R(p)\cap \sigma$. Then, $p\in \kappa(r)\cap \kappa(r')$, so $\kappa(r)=\kappa(r')$ by Eq.~\eqref{eq: equiv condition 1}. Since $p'\in \kappa(r)$, it follows that $p'\in \kappa(r')$ and hence $r '\in R(p') \cap \sigma$. Thus, $ R(p)\cap \sigma\subseteq R(p')\cap \sigma$ and, by the symmetry of the argument for $p\leftrightarrow p'$, $R(p)\cap \sigma=R(p')\cap \sigma$.
If no such $r$ exists, then $R(p,p') \cap \sigma = \varnothing$.

\noindent
\eqref{eq: equiv condition 2} $\implies $ \eqref{eq: equiv condition 1}: Assume there exists $p\in \kappa(r)\cap \kappa(r')$, so that $r,r'\in R(p)\cap \sigma$. Take any $p'\in \kappa(r)$. Then, $r\in R(p,p') \cap \sigma $. From Eq.~\eqref{eq: equiv condition 2}, this implies $R(p)\cap\sigma = R(p') \cap \sigma$. Hence, $r'\in R(p')\cap \sigma $, i.e.~$p'\in\kappa(r')$. Thus, $\kappa(r)\subseteq \kappa(r')$, and, by symmetry, $\kappa(r)=\kappa(r')$.
If $p$ does not exist, then $\kappa(r)\cap \kappa(r') = \varnothing$.
\end{proof}
\noindent
For $\sigma=\sigma_{AS}$, this condition means that all relational operators maximally spread over the total charges in $R(p,p')=R(p)=R(p')$ for every $p,p'\in \sigma_S$ except if $R(p,p') =\varnothing$. In contrast, if the condition does not hold, relational operators of the form $\mathsf{R}_A[\ket{p}\bra{p'}_S]$ with $p\neq p'$ may result in a smaller spread $R(p,p')\subsetneq R(p),R(p')$, depending on the choice of $p,p'\in \sigma_S$. Furthermore, Proposition \ref{prop: effective ideality} could shed light on the physical meaning of the condition for the space of relational operators to be an algebra of operators. Namely, if $R(p,p')\neq \varnothing$ for some $p,p'\in \sigma_S$, the condition says that $$R(p)= R(p') \implies p+\sigma_A=p'+\sigma_A \implies\sigma_A+(p-p')=\sigma_A.$$
Looking at the aforementioned proposition for effectively ideal perspectives, we conclude that for those charge values the QRF behaves like an effectively ideal one. In addition, the condition admits a geometrical interpretation in terms of the graph of the reduction function. Firstly, the condition on $R(p,p')$ means that two charges of $S$ either occur in exactly the same total-charge sectors, or never occur in the same sector. If $p$ and $p'$ coexist in one sector, they coexist in all sectors where either appears. Secondly, the condition on $\kappa(r)$ in the lemma above means that two total charges either give exactly the same reduced spectrum, or no common charge at all. Therefore, both conditions show that the graph of $\kappa$ is a disjoint union of rectangles $\kappa^{-1}(k)\times k$.

Finally, the theorems in Section \ref{sec: What do relational operators generate?} are proved below:
\begin{proof}[Proof of Theorem \ref{thm 2}]
    Theorem \ref{thm 2} directly follows from Theorem \ref{Theorems projected onto sigma} for $\sigma=\sigma_{AS}$.
\end{proof}

\begin{proof}[Proof of Theorem \ref{thm 1}]\,
\begin{enumerate}
    \item The ``only if'' direction follows from Theorem~\ref{Theorems projected onto sigma} (parts 1 and 2) for $\sigma=\sigma_{AS}$. Conversely, $\mathcal{A}_{S:A|A}\cong\mathcal{O}_S$ requires a single $\kappa$-sector, so $\kappa$ is constant. Since $s\in\kappa(s+a)$ for all $s\in\sigma_S$ and $a\in\sigma_A$, this constant is $\sigma_S$, i.e.\ the perspective is effectively ideal.
    \item This proof relies on the fact that the reduction function of the trivial QRF is injective:
    \begin{equation}
        \kappa(r)= r-\sigma_A=\{r-a\},
    \end{equation}
    where we used that the charge spectrum of the trivial QRF, by definition, contains a single charge $a$, resulting in $ r-\sigma_A \subseteq \sigma_S$ for any $\sigma_S$. Thus, from Theorem \ref{thm 2},
    \begin{equation}
        \mathcal{A}_{S:A|L}
    = \mathsf{G}_{AS}[\mathcal{O}_{AS}].
    \end{equation}
    In addition, for all $r\in \sigma_{AS}$, $$p,p'\in\kappa(r)= \{r-a\}\implies p=p'\implies R(p,p')=p+\sigma_A=p'+\sigma_A.$$ 
    Thus, from Theorem \ref{Theorems projected onto sigma} (part 1),
    \begin{equation}
        \mathcal{A}_{S:A|L}
    =\mathsf R_A[\mathcal{O}_S].
    \end{equation}
    Conversely, assume this equality holds. Hence, Theorem \ref{thm 2} shows that $\kappa$ is injective. Then, for all $r\neq r'$, $\kappa(r) \neq \kappa(r')$. I.e., 
    \begin{equation}\label{no overlaps}
        \mathcal{A}_{S:A|L}
    = \mathsf{R}_{A}[\mathcal{O}_{S}] \implies \kappa(r)\cap \kappa(r')=\varnothing \quad \forall \; r\neq r'.
    \end{equation}
    Suppose $A$ is not trivial. Choose $a\neq a'$ in $\sigma_A$ and any $s\in \sigma_S$. Define $r=a+s$ and $r'=a'+s$. Then,
    $$s= r-a\in r-\sigma_A \implies s\in \kappa(r) $$
    and, similarly, $s\in \kappa(r')$, while $r,r'\in \sigma_{AS}$ and $r\neq r'$. Thus, $$s\in \kappa(r)\cap \kappa(r') \implies \kappa(r)\cap \kappa(r') \neq \varnothing,$$
    which contradicts Eq.~\eqref{no overlaps}. Hence, $A$ is trivial.
\end{enumerate}
\end{proof}

\section{Proof of Isomorphism Relation \eqref{subspace isom to A2}}\label{app: Proof of Isomorphism}

For Abelian groups, one could argue that an isomorphism $\hat{V}^{\to S}$ can also be constructed for the system of interest $S$ similar to the QRF jump of $A$ \cite{Garmier_2025}. Then, if $d_A \leq d_S$, $S$ effectively serves as an ideal QRF restricted to the total charges in $R_2$:
\begin{equation}
    \mathcal{A}_{A:S|S}^{R_2} = \left(\bigoplus_{r\in R_2} \hat{\mathrm{id}}_{r,X}\right)\otimes \mathcal{O}_A,
\end{equation}
and using the inverse of $\hat{V}^{\to S}$,
\begin{equation}
    \mathcal{A}_{A:S|L}^{R_2} =(\mathsf{V}^{\to S})^{-1} \left[ \left(\bigoplus_{r\in R_2} \hat{\mathrm{id}}_{r,X}\right)\otimes \mathcal{O}_A \right].
\end{equation}
By definition,
\begin{equation}
    \mathcal{A}_{A:S|L}^{R_2}\subseteq \mathsf{G}_{AS} [\mathcal{O}_{AS}]^{R_2} =\mathcal{A}_{S:A|L}^{R_2} \quad \text{and} \quad \exists\; \mathcal{K}_{S:A|L} \subseteq \mathcal{A}_{S:A|L}^{R_2}:\; \mathcal{K}_{S:A|L} = \mathcal{A}_{A:S|L}^{R_2}.
\end{equation}
As a result,
\begin{equation}
    \mathcal{K}_{S:A|A}  := \mathsf{V}^{\to A}[\mathcal{K}_{S:A|L}]= \mathsf{V}^{\to A} \circ (\mathsf{V}^{\to S})^{-1} \left[ \left(\bigoplus_{r\in R_2} \hat{\mathrm{id}}_{r,X}\right)\otimes \mathcal{O}_A \right]\subseteq \mathcal{A}_{S:A|A} \implies \mathcal{K}_{S:A|A} \cong \mathcal{O}_A,
\end{equation}
where we have used that $\hat{\Pi}_{R_2}^{|L} \in \mathcal{A}_{S:A|L}$ so that
$\mathcal{A}_{S:A|L}^{R_2} \subseteq \mathcal{A}_{S:A|L}$.

\section{Success Probability of Relational Momentum Translation}\label{app: Success Probability of Relational Momentum Translation}

Here, we prove the success probability in Eq.~\eqref{prob given relational state}, following the discussion in Subsection \ref{subsec: Interpretation of Information Gain}. Recall that the probability of a successful momentum translation from the perspective of $A$ is given by Eq.~\eqref{prob of relational translation by p}:
\begin{equation}\label{eq: a bit more explicit form}
    P_{\text{succ}}=\mathrm{tr}\left(\hat{\pi}_A (p) \hat{\rho}_A\right) = \int_{\sigma_{A}} dk\; \chi_{\sigma_{A}+p}(k)\bra{k}\hat{\rho}_A\ket{k}_A= \int_{a_1+p}^{a_2} dk \;\bra{k}\hat{\rho}_A\ket{k}_A,
\end{equation}
where $\hat{\rho}_A=\mathrm{tr}_S\left(\hat \rho_{S:A|L}\right)$ and
$\chi_{\sigma_{A}+p}$ is the indicator function of $\sigma_{A}+p$. If we assume that Alice has access to a preparation device that outputs states relationalized with the QRF, given her operational restrictions, $\hat \rho_{S:A|L}\in  \mathsf{R}_A[\mathcal{O}_S]$. As a result,
\begin{equation}
    \hat{\rho}_A = \frac{1}{\mathrm{tr}(\hat{\mathrm{id}}_A)} \cdot\hat{\mathrm{id}}_A
\end{equation}
is the maximally mixed state. However, $\hat{\rho}_A$ is not a proper density operator, since the Hilbert space of $A$ is infinite-dimensional and $\mathrm{tr}(\hat{\mathrm{id}}_A) =\delta(0) \cdot d_A = \infty$. The maximally mixed state can nevertheless be defined by regularization. More specifically, we consider a quantum system $A'$ in a periodic box $[-L/2,L/2]$ with a discrete momentum spectrum with spacing $\epsilon=2\pi/L$: $\sigma_{A'}=[a_1,a_2]_{\epsilon \mathbb Z}=\{a_1,a_1+\epsilon, a_1+2 \epsilon,..., a_2-\epsilon, a_2\}$.
Then, the maximally mixed state is defined as
\begin{equation}
    \hat{\rho}_{A'}=\frac{1}{d}\cdot \hat{\mathrm{id}}_{A'},
\end{equation}
where $d = \epsilon^{-1} d_A + 1$ is the dimension of the Hilbert space of $A'$, such that
\begin{equation}
    \mathrm{tr}\left(\hat{\pi}_{A'} (p) \hat{\rho}_{A'}\right) = \sum_{k\in \sigma_{A'}} \chi_{\sigma_{A'}+p}(k) \bra{k}\hat{\rho}_{A'}\ket{k}_{A'}=1-\frac{p}{d_A+\epsilon}
\end{equation}
where $\hat{\pi}_{A'} (p)$ is the discrete analogue of $\hat{\pi}_{A}(p)$. Consequently, it is natural to consider that the continuum limit $\epsilon \to 0$ yields the success probability as follows
\begin{equation}
     P_{\text{succ}}=\mathrm{tr}\left(\hat{\pi}_A (p) \hat{\rho}_A\right):=\lim_{\epsilon\to 0} \mathrm{tr}\left(\hat{\pi}_{A'} (p) \hat{\rho}_{A'}\right) = \lim_{\epsilon\to 0} \left(1-\frac{p}{d_A+\epsilon}\right) = 1- \frac{p}{d_A},
\end{equation}
for $0<p\leq d_A$.

It is important to mention that an observer without access to the external laboratory frame can generally assign the most general $G$-invariant state instead of the state given by the relationalization map. If the perspective of $A$ is fully non-ideal or optimal, this will also be the most general state of $S{:}A|L$, based on Theorem \ref{thm 2} and Section \ref{sec: Accessible Information}. Then, $\hat{\rho}_A$ is not a reduced density operator, due to the non-compactness of $G=\mathbb R$: 
\begin{equation}
    \hat{\rho}_A= \mathrm{tr}_S\!\left(\mathsf{G}_{AS}[\hat{\sigma}_{AS}]\right)
= \frac{1}{|G|} \int_{G} dg \; \hat{U}_A(g) \hat{\sigma}_{A} 
\hat{U}_A(g)^{\dagger},
\end{equation}
where $\hat{\sigma}_{AS}$ is an arbitrary state from the perspective of $L$ and $|G|=\infty$ is the Haar measure of $\mathbb R$. Proceeding with a box regularization, the normalization factor $|G|$ cancels out and the success probability becomes
\begin{equation}
    P_{\text{succ}}=  \int_{a_1+p}^{a_2} dk  \;\bra{k} \hat{\sigma}_A\ket{k}_A.
\end{equation}

\section{Sequential Relational Temporal Measurement}\label{app: Sequential Relational Temporal Measurement}

Here, we briefly present the sequential relational measurement of time discussed in Subsection \ref{subsec: Interpretation of Information Gain}. We assume $G=\mathrm U(1)=(\mathbb{R}/2\pi,+)$ so that $A$ and $S$ are quantum clocks with energy spectra $\sigma_A=[a_1,a_2]_{\mathbb Z}$ and $\sigma_S=[s_1,s_2]_{\mathbb Z}$. For notational simplicity, we drop the subscript $S{:}A|A$ as our mathematical analysis will be presented from the perspective of $A$. We define the relational temporal measurement through the relational POVM with elements
\begin{equation}\label{relational time POVM}
        \hat{M}(t):=\mathsf{V}^{\to A} \circ \mathsf{R}_A[\ket{t}\bra{t}_S]=\sum_{r\in \sigma_{AS}}\ket{r}\bra{r}_{X}\otimes \hat{M}_{\kappa(r),S}(t)
\end{equation}
for every $t\in G$, where
\begin{equation}
    \hat{M}_{\kappa(r),S}(t) := \hat{\pi}_{\kappa(r),S}\ket{t}\bra{t}_S\hat{\pi}_{\kappa(r),S} .
\end{equation}
Then, Alice performs the temporal measurement from the perspective of the QRF via the Lüders instrument, and the post-measurement state, having obtained the outcome $t\in G$, is
\begin{equation}
    \hat{\rho}^{(t)}:=\frac{\mathsf{M}(t)[\hat{\rho}]}{P(t)},
\end{equation}
where $\hat{\rho}$ is the initial state of $S{:}A|A$ and the Lüders update rule dictates that
\begin{equation}
    \mathsf{M}(t)[\hat{\rho}]:= \sqrt{\hat{M}(t)} \, \hat{\rho}\,\sqrt{\hat{M}(t)}
\end{equation}
and 
\begin{equation}
    P(t)=\mathrm{tr}(\mathsf{M}(t)[\hat{\rho}])=\mathrm{tr}(\hat{M}(t)\hat{\rho}).
\end{equation}
When Alice measures \emph{again}, the probability of obtaining time $t'$ reads
\begin{equation}\label{prob of second measurement}
    P(t'|t)=\mathrm{tr}(\mathsf{M}(t')[\hat{\rho}^{(t)}])=\frac{\mathrm{tr}(\hat{M}(t')\mathsf{M}(t)[\hat{\rho}])}{P(t)}=\frac{\mathrm{tr}(\mathsf{M}^{\dagger}(t)[\hat{M}(t')]\hat{\rho})}{P(t)}.
\end{equation}
Hence, the second measurement conditional on the outcomes of the first measurement corresponds to a measurement with outcomes $(t,t')\in G\times G$ that is defined by the POVM elements
\begin{equation}\label{generalized POVM elements1}
    \hat{A}(t,t'):=\mathsf{M}^{ \dagger}(t)[\hat{M}(t')]=\sqrt{\hat{M}(t)} \, \hat{M}(t')\,\sqrt{\hat{M}(t)},
\end{equation}
such that a joint probability distribution is defined as
\begin{equation}\label{joint probability distribution}
    P(t,t')= P(t)P(t'|t).
\end{equation}
From Eq.~\eqref{relational time POVM}, the square root of the relational POVM element is
\begin{equation*}
        \sqrt{\hat{M}(t)}=\sum_{r\in \sigma_{AS}}\ket{r}\bra{r}_{X}\otimes  \frac{\hat{M}_{\kappa(r),S}(t)}{\sqrt{\bra{t}\hat{\pi}_{\kappa(r),S}\ket{t}}}.
\end{equation*}
This leads to the effective POVM elements
\begin{equation}\label{generalized POVM elements2}
\begin{split}
        \hat{A}(t,t')=\sum_{r\in \sigma_{AS}}\ket{r}\bra{r}_{X}\otimes \sqrt{\hat{M}_{\kappa(r),S}(t)}\hat{M}_{\kappa(r),S}(t')\sqrt{\hat{M}_{\kappa(r),S}(t)}=\sum_{r\in \sigma_{AS}}\ket{r}\bra{r}_{X}\otimes \frac{|\braket{t'|\hat{\pi}_{\kappa(r),S}|t}|^2}{\bra{t}\hat{\pi}_{\kappa(r),S}\ket{t}} \hat {M}_{\kappa(r),S}(t),
\end{split}
\end{equation}
where 
\begin{equation}\label{overlap as a function of kappa(r)}
   |\braket{t'|\hat{\pi}_{\kappa(r),S}|t}|^2= \frac{1}{(2\pi)^2} \Bigg|\sum_{E\in \kappa(r)}e^{-iE(t-t')}\Bigg|^2=\frac{1}{(2\pi)^2}\frac{\sin^2\left(|\kappa(r)|\frac{t'-t}{2}\right)}{\sin^2\left(\frac{t'-t}{2}\right)},
\end{equation}
and $|\kappa(r)|$ denotes the cardinality of the reduced spectrum.
As a result, the final form of the effective POVM elements is
\begin{equation}
    \hat{A}(t,t')=\frac{1}{2\pi}\sum_{r\in \sigma_{AS}}\ket{r}\bra{r}_{X}\otimes \frac{\sin^2\left(|\kappa(r)|\frac{t'-t}{2}\right)}{|\kappa(r)|\sin^2\left(\frac{t'-t}{2}\right)}\hat {M}_{\kappa(r),S}(t).
\end{equation}
According to the reduction function in Eqs.~\eqref{setofsets|A} and \eqref{setofsets|B}, from partially ideal and fully non-ideal QRF perspectives, for $r\in R_1\cup R_3$, the overlap \eqref{overlap as a function of kappa(r)} depends on the total energy eigenvalue through $|\kappa(r)|$. This entails that these POVM elements do not spread over as many total-energy sectors as relational operators do. Consequently, the POVM elements
\begin{equation}
    \hat{A}(t,t') \in \mathcal{A}_{S:A|A}\backslash\mathsf{V}^{\to A} \circ\mathsf{R}_{A}[\mathcal{O}_S]
\end{equation}
define a general $G$-invariant measurement, and Alice obtains a probability distribution that reveals more $G$-invariant information than before. This information gain is interpreted as a consequence of the back-reaction caused by the joint measurement on $A$ and $S$. Importantly, the bounded resources of the QRF yield the non-projective temporal measurement, resulting in the non-trivial overlap \eqref{overlap as a function of kappa(r)}. 

The back-reaction caused by a relational measurement can also be understood from another viewpoint. Operationally, we can interpret the relational measurement as a sequence of measurements with POVMs $\{ \hat{M}_{\kappa(r),S}(t)\}_t$ for every $r\in \sigma_{AS}$ and averaging over all total charges. If the QRF is not effectively ideal, each sector-dependent POVM is different for $r\in R_1\cup R_3$ and may not describe a temporal measurement. In contrast, in the ideal case, the same temporal measurement is identically repeated on all total-energy sectors, which is equivalent to performing a single temporal measurement, due to $\kappa(r) = \sigma_S$ for all $r$. A sector-dependent measurement may even correspond to a trivial energy measurement. For instance, if $\sigma_A=\{0,1,2,3,4\}$ and $\sigma_{S}=\{0,1,2\}$, the sector-dependent measurement for $r=6$ is defined by the POVM elements $\hat{M}_{\kappa(6),S}(t)=(2\pi)^{-1}\ket{2}\bra{2}_S$ for all $t\in [0,2\pi)$, as follows from the right-hand side of Fig.~\ref{FIG.3}. For $r=5$, the sector-dependent POVM corresponds to a temporal measurement on a smaller system with energy spectrum $\kappa(5)\subsetneq \sigma_{S}$. Therefore, in the fully non-ideal and partially ideal cases, the back-reaction after a relational measurement can be interpreted as a consequence of the multiple non-trivial measurements on each total-charge sector.

\end{document}